\documentclass[11pt]{article}

\usepackage[T1]{fontenc}
\usepackage[utf8]{inputenc}
\usepackage{amsmath}
\usepackage{booktabs}
\usepackage{graphicx}
\usepackage{siunitx}
\usepackage{enumitem}
\usepackage{placeins}
\usepackage[numbers,sort&compress]{natbib}
\usepackage{subcaption}
\usepackage[margin=1in]{geometry}
\usepackage{microtype}
\usepackage{xcolor}
\usepackage{tikz}
\usetikzlibrary{shapes,arrows,calc,positioning,matrix,math}
\usepackage[hidelinks,hypertexnames=false]{hyperref}

\title{Residual-Guided In Situ Neural Surrogates for Accelerating Multiphysics CFD}
\author{Ryan D. DeBoskey\textsuperscript{1,*},
Trushant K. Patel\textsuperscript{1},
David A. Kessler\textsuperscript{1},\\
Ryan F. Johnson\textsuperscript{2}, and
Brian T. Bojko\textsuperscript{1}\\[0.6em]
\small\textsuperscript{1}Laboratories for Computational Physics and Fluid Dynamics,\\[-0.1em]
\small U.S. Naval Research Laboratory, Washington, DC 20375, USA\\[0.3em]
\small\textsuperscript{2}Department of Mechanical Engineering,\\[-0.1em]
\small Carnegie Mellon University, 5000 Forbes Ave, Pittsburgh, PA 15213, USA\\[0.5em]
\small\textsuperscript{*}\href{mailto:ryan.d.deboskey.civ@us.navy.mil}{ryan.d.deboskey.civ@us.navy.mil}}
\date{}

\begin{document}
\maketitle

\begin{abstract}
Repeated evaluation of expensive physics models can bottleneck unsteady computational fluid dynamics simulations. This work presents a fully in-situ neural-network framework that collects training data from a detailed model, trains and deploys a compact surrogate within the CFD solver, and uses physical-residual auditing to trigger nonlinear fallback and retraining. This eliminates the need for pre-existing reduced models and offline training data while tailoring the surrogate to the states encountered in each simulation. The methodology is applied to a semi-detailed solid fuel pyrolysis boundary condition in unsteady large-eddy simulations of an opposed-flow burner (OFB) and solid-fuel ramjet (SFRJ). The nonlinear reference model is compared with an \textit{a priori} network trained on quasi-one-dimensional flames, a fixed in-situ network, a residual-guided Greedy network with retraining, and NN preconditioning of the nonlinear solver. Results show that direct inference reduces the single-thread boundary-call cost from 425 to 1.75~$\mu$s and provides $>10\times$ acceleration in the tested GPU calculations. Overall, in-situ training considerably outperforms \textit{a priori} training. The Greedy strategy reduces the average OFB field and radial-statistics errors to 0.62\% and 1.08\%, respectively, and provides the lowest aggregate errors in the SFRJ. These results show that residual-guided in-situ training can replace expensive coupled-interface solves while retaining accurate unsteady CFD predictions.
\end{abstract}

\section{Introduction}

Modern computational fluid dynamics (CFD) simulations of engineering interest are increasingly faced with the challenge of large-scale, time-resolved, multiphase problems. Under extreme conditions, such as those found in hypersonic flow environments, simulations require simultaneous modeling of aeroelastic responses, conjugate heat transfer, and heterogeneous surface chemistry at physics interfaces \cite{mcnamara_review_2011,hypersonic_review,Dennis2019,SCHERDING2025109404}.
Detailed model evaluations must be performed at every time step and sub-iteration to retain nominal time accuracy and numerical stability \cite{FIELDS2026104497}, and can quickly become the singular computational bottleneck, dominating total wall time and limiting achievable simulation fidelity \cite{jaure2011comparisons}.
For many problems a coupled interface is a small and spatially localized portion of the total computational domain, which complicates effective load balancing on massively parallel hardware \cite{DEVINE2005133}.
This bottleneck is generic to a wide range of engineering-critical problems, including conjugate heat transfer \cite{DUCHAINE2009550,jaure2011comparisons,fluid-thermal2026}, aeroelastic fluid-structure interaction \cite{jay2024_sbli_fsi,mcnamara_review_2011}, solid pyrolysis and ablation \cite{BOJKO2025113829,vaidya2026,ablationDNS}, and wall models \cite{larsson2016large}.
As a consequence, practitioners frequently resort to reduced models to manage computational costs.  However, reduced models are inherently limited in generalizability and introduce compounding uncertainties when integrated together with many physics models.

Neural networks (NNs) have received extensive attention as a means of accelerating CFD simulations, offering compact parametric representations that scale efficiently on graphics processing unit (GPU) hardware \cite{KUMAR2024131212,ML_review}.
As universal function approximators \cite{zou2009overview}, NNs have been successfully applied in a range of relevant problems including combustion chemistry acceleration \cite{blasco1998nn,wmles_ann} and flamelet tabulation \cite{nejaamtheen2024comprehensive}. Notably, physics-informed variants can impose governing equations through soft loss penalties or, with suitable architectures, hard constraints \cite{cai2021physics,horne2026hard}.
A central limitation shared by most NN-based accelerators in CFD is the reliance on offline, \textit{a priori} training: model training is completed before the simulation begins, using data assumed to be representative of the conditions that will be encountered.
As the complexity of problems continues to grow, representative low-cost models become increasingly difficult to formulate and the specificity of the resulting model to the actual simulation domain becomes harder to guarantee.
Further, the burden of collecting representative training data, training, validating, and maintaining a separate NN model for each new problem class falls on the user.

In-situ adaptive tabulation (ISAT) and related methods demonstrate that expensive physics mappings can be learned and adapted during a simulation rather than prescribed entirely \textit{a priori} \cite{Pope01011997,Haworth2011,yang1998isat,contino2011coupling,singer2004isat}. The present work extends this concept using compact NN inference and residual-guided online adaptation, taking additional inspiration from related adaptive online learning strategies \cite{peherstorfer2016dynamic,online_adaptive_bases,PhysRevFluidsScherding,SCHERDING2025109404}. Rather than training a surrogate offline, the NN is trained dynamically using data generated directly by a detailed model employed within the specific simulation domain.
This strategy ensures that the learned surrogate is implicitly tailored to the exact physics of the problem at hand, both covering only the relevant physics in the given simulation and removing the requirements of pre-existing reduced models or any \textit{a priori} training data.
An additional advantage of in-situ methods is the ability to directly implement higher fidelity (costly) models directly into large-scale CFD simulations, absorbing the high costs upfront (for a short duration) before switching to the compact trained model.
The use of neural networks provides a compact, fixed-size parametric model that scales naturally on GPU hardware, avoiding the memory growth associated with tabulation-based methods \cite{Pope01011997}. For a dense network with layer widths $n_0,\ldots,n_L$, the parameter count is $P_{\rm NN}=\sum_{l=0}^{L-1}(n_l+1)n_{l+1}$, such that model storage and inference cost are $O(P_{\rm NN})$ and remain independent of the number of training samples. Inference does not require storing the training samples, although they may be retained for optional retraining or fine-tuning. In comparison, a regular table with $k$ points in each of $d$ dimensions requires $O(k^d)$ storage.
The present framework combines compact NN inference with residual-based acceptance for dynamic model adaptation.  Unaccepted model predictions are rejected, triggering reference-model fallback and subsequent NN retraining.

We apply this methodology to the NN compression of a coupled nonlinear interface boundary condition.
NN compression is particularly attractive for boundary condition models because the ratio of interface to interior elements is relatively small, resulting in a narrower state space that is more amenable to compression. Near-wall states are typically more constrained because characteristic turbulent length scales decrease toward the wall, while heat loss and strain near the wall may also modify or quench nearby flames \cite{pope2000turbulent,poinsot1993flamewall}.
Specifically, the application is a pyrolysis model for solid fuel combustion within large-eddy simulations (LES) of an opposed-flow burner (OFB) and a solid-fuel ramjet (SFRJ).
Solid fuels such as hydroxyl-terminated polybutadiene (HTPB) are of direct interest for air-breathing propulsion systems \cite{Krishnan1998,BOJKO2025113829}, and accurate modeling of the solid-fuel pyrolysis process is critical for predicting overall fuel/air ratio and combustor performance.

The remainder of this paper is organized as follows. Section~\ref{sec2} describes the reacting-flow equations, pyrolysis boundary condition, in-situ NN methodology, and physical configurations. Section~\ref{sec3} evaluates computational performance, training behavior, robustness to residual tolerance and random initialization, prediction accuracy, and generalization to the SFRJ, and Section~\ref{sec4} summarizes the main conclusions and directions for future work.

\section{Numerical Methodology}\label{sec2}

\subsection{Governing Equations}

Inside the fluid domain, we solve the compressible, multicomponent, chemically reacting Navier-Stokes equations, given generally by:
\begin{equation}
\frac{\partial y}{\partial t}+\nabla\cdot\mathcal{F}\left(y,\nabla y\right)-\mathcal{S}\left(y\right)=0,\label{eq:conservation-law-strong-form}
\end{equation}
where $y$ is the state vector, $\nabla y$ is its spatial gradient,
$t$ is time, $\mathcal{F}(y,\nabla y)=\mathcal{F}^{c}(y)-\mathcal{F}^{v}(y,\nabla y)$ is the total flux, decomposed into convective and viscous contributions, and $\mathcal{S}=\left(0,\ldots,0,0,\omega_{1},\ldots,\omega_{n_{s}}\right)^{T}$
is the chemical source term, with $\omega_{i}$ corresponding to the
net chemical production rate of the $i$th species. The physical coordinates are
denoted by $x=(x_{1},\ldots,x_{d})$, where $d$ is the number of spatial dimensions. The vector of state variables
is expanded as:

\begin{equation}
y=\left(\rho v_{1},\ldots,\rho v_{d},\rho e_{t},C_{1},\ldots,C_{n_{s}}\right)^{T},\label{eq:reacting-navier-stokes-state}
\end{equation}
where $\rho$ is density, $v=\left(v_{1},\ldots,v_{d}\right)$ is
the velocity vector, $e_{t}$ is the specific total energy, $C=\left(C_{1},\ldots,C_{n_{s}}\right)$
is the vector of molar concentrations, and $n_{s}$ is the number
of species.
The net production of each species $i$, $\omega_{i}$, is modeled using finite-rate chemistry:

\begin{equation}
\omega_{i} = \sum_{j=1}^{n_r}\nu_{ij}\left(k_{f_j}\prod_{k=1}^{n_s}C_k^{b^{\prime}_{k,j}} - k_{r_j}\prod_{k=1}^{n_s}C_k^{b^{\prime\prime}_{k,j}} \right), \label{eqn.finite}
\end{equation}

\noindent for a system of $n_r$ chemical reactions, where $b^{\prime}_{i,j}$ and $b^{\prime\prime}_{i,j}$ are the reactant and product stoichiometric coefficients, respectively, and $\nu_{ij}=b^{\prime\prime}_{i,j}-b^{\prime}_{i,j}$.
This work utilizes a 21-species, 109-reaction, pressure-comprehensive skeletal kinetics model developed for hybrid rocket applications by Ciottoli et al. \cite{Ciotolli2017} to describe the gas-phase combustion of 1,3-butadiene ($\mathrm{C_4 H_6}$).

Species thermodynamic properties are evaluated using NASA polynomial fits \citep{Mcb02}. Mixture viscosity and thermal conductivity are evaluated using the Wilke and Mathur models \citep{Wil50,Mat67}, respectively, and mixture-averaged diffusion includes a mass-conserving correction \citep{Cof81,Hou11}. A complete description of the constitutive relations is provided in prior publications by the authors \citep{DEBOSKEY2025CNF,DEBOSKEY2026CNF}. Equations \ref{eq:conservation-law-strong-form}--\ref{eqn.finite} are solved using an extended version of the JENRE\textsuperscript\textregistered{} Multiphysics Framework, which includes solid-gas coupling and NN inference. The underlying flow solver uses a nodal discontinuous Galerkin (DG) finite-element formulation with DG ($p=1$) basis functions for implicit LES. The HLLC approximate Riemann solver is used to compute the numerical flux across adjacent element faces, and the Bassi-Rebay (BR2) method \citep{Hartmann2008} is used to discretize the viscous fluxes. Time integration is performed explicitly using an 11-stage, second-order strong stability-preserving Runge-Kutta method \citep{ketcheson2008highly}. Reaction source terms are applied using a Strang-splitting approach, in which the system of stiff chemical reaction rate laws is integrated implicitly using the DGODE method described by Johnson and Kercher \cite{Johnson2020}.

\subsection{Solid Fuel Pyrolysis Model}

For the interfacial solid-gas coupling, we utilize a model for the pyrolysis of the solid fuel grain as described in previous work \citep{BOJKO2025113829,DEBOSKEY2025CNF,DEBOSKEY2026CNF}, which has been shown to successfully reproduce experimental flame structure for the OFB and solid fuel ramjet (SFRJ) configurations. The model assumes that the thermochemistry reaches equilibrium infinitely fast in comparison to the fluid dynamics, thus reducing to a steady-state boundary condition for the gas-phase flow which solves for the boundary temperature, $T_w$, mass flux, $\dot{m}''_s$, and concentrations, $C_i$, of the solid fuel grain according to the coupled nonlinear system:
\begin{equation}
\mathcal{F}(y_b)
=
\left(F_1,\dots,F_{n_s},G\right)
=
0,
\label{eqn:solid_system}
\end{equation}
\begin{equation}
F_i=
C_i v
-D_i\left(
\frac{\partial C_i}{\partial n}
-\frac{C_i}{\rho}\frac{\partial\rho}{\partial n}
\right)
-S_i,
\label{eqn:solid_species}
\end{equation}
\begin{equation}
G=
\dot{m}''_s(h_s-h_g)
-\lambda\frac{\partial T}{\partial n},
\label{eqn:solid_energy}
\end{equation}

\noindent where $F_i$ denotes the species-flux residual for species $i$, and $G$ denotes the energy residual. The boundary state is $y_b=\left(C_1,\dots,C_{n_s},T_w\right)$, $D_i$ is the species diffusivity calculated from the boundary state, $\rho$ is the gas density computed from the boundary concentrations, $v=\dot{m}''_s/\rho$ is the blowing velocity, $S_i$ is the surface production rate, and $\lambda$ is the thermal conductivity. Only the gaseous fuel species, $\mathrm{C_4H_6}$, indexed by $s$, has a nonzero surface production rate. All other species satisfy $S_i=0$ for $i\ne s$, corresponding to zero net flux across the interface. The mass flux is computed using an Arrhenius pyrolysis model:

\begin{equation}
 \dot{m}''_s=S_sW_s=\rho_s l_r A_{\mathrm{p}}\exp\left(-\frac{E_{\mathrm{p}}}{R T_w}\right),
\end{equation}

 \noindent where $\rho_s$ is the solid density, $l_r$ is the reaction-zone thickness, $A_{\mathrm{p}}$ is the pre-exponential factor, $E_{\mathrm{p}}$ is the activation energy, and $R$ is the universal gas constant. Derivatives are evaluated in the interface-normal direction, $\hat{n}$, using the boundary cell's finite-element gradient together with the predicted boundary and interior states. At steady state, the conductive heat flux into the fuel accounts for the sensible enthalpy rise of the solid \citep{BOJKO2025113829}; consequently, $h_s$ contains only the heat of formation of the fuel, $h_f^o$, while $h_g$ denotes the gas-phase fuel enthalpy. The solid fuel is modeled as an idealized HTPB-like polymer that fully converts to gaseous butadiene, $\mathrm{C_4H_6}$. The thermophysical properties and Arrhenius pyrolysis parameters are taken from \cite{arisawa1996flash} and previous work \citep{DEBOSKEY2025CNF}.

The coupled residual $\mathcal{F}(y_b)=(F_1,\ldots,F_{n_s},G)=0$ is solved using Newton iteration. At iteration $k$, the boundary state is updated as $y_b^{k+1}=y_b^k+\Delta y$, with $\Delta y$ determined by the linearized system:
\begin{equation}
\mathcal{J}(y_b^k)\Delta y=-\mathcal{F}(y_b^k) \qquad
\mathcal{J}(y_b^k)=\frac{\partial\mathcal{F}}{\partial y_b},
\label{eqn:solid_newton}
\end{equation}

\noindent where the Jacobian, $\mathcal{J}(y_b^k)$, is evaluated analytically.  We validate the entire solver before assessing neural-network acceleration.  The residual decreases by approximately one order of magnitude per iteration, reaching the specified tolerance in roughly four iterations. Thus, the performance baseline uses a rapidly convergent Newton implementation with an analytic Jacobian. The dominant cost is the repeated nonsymmetric linear solve in Equation~\eqref{eqn:solid_newton}, which introduces memory traffic and divergent iterative work on GPU hardware \cite{curtis2017gpu}.

\subsection{In-Situ Neural Network Training and Cases}

\begin{figure}[!htbp]
    \centering
    \begin{tikzpicture}[scale=1, transform shape]
            \node[circle, draw, minimum size=0.3cm, fill=yellow] (I-1) at (0,2.0) {};
            \node[anchor=east] at (I-1.west) {$T$};

            \node[circle, draw, minimum size=0.3cm, fill=yellow] (I-2) at (0,1.0) {};
            \node[anchor=east] at (I-2.west) {$P$};

            \node[circle, draw, minimum size=0.3cm, fill=yellow] (I-3) at (0,0.0) {};
            \node[anchor=east] at (I-3.west) {$\Delta x$};

            \node[circle, draw, minimum size=0.3cm, fill=yellow] (I-4) at (0,-1.0) {};
            \node[anchor=east] at (I-4.west) {$Y_1$};

            \node (I-dots) at (0,-1.75) {$\vdots$};

            \node[circle, draw, minimum size=0.3cm, fill=yellow] (I-5) at (0,-2.5) {};
            \node[anchor=east] at (I-5.west) {$Y_N$};

            \foreach \i in {1,...,4} {
                \node[circle, draw, minimum size=0.3cm, fill=green] (H1-\i) at (2,2.75-\i*0.5) {};
            }
            \foreach \i in {5,6} {
                \node (H1-\i) at (2,2.75-\i*0.5) {$\vdots$};
            }
            \foreach \i in {7,...,10} {
                \node[circle, draw, minimum size=0.3cm, fill=green] (H1-\i) at (2,2.75-\i*0.5) {};
            }

            \foreach \i in {1,...,4} {
                \node[circle, draw, minimum size=0.3cm, fill=green] (H2-\i) at (4,2.75-\i*0.5) {};
            }
            \foreach \i in {5,6} {
                \node (H2-\i) at (4,2.75-\i*0.5) {$\vdots$};
            }
            \foreach \i in {7,...,10} {
                \node[circle, draw, minimum size=0.3cm, fill=green] (H2-\i) at (4,2.75-\i*0.5) {};
            }

            \node[circle, draw, minimum size=0.3cm, fill=blue] (O-1) at (6,1.5) {};
            \node[anchor=west] at (O-1.east) {$T_w$};

            \node[circle, draw, minimum size=0.3cm, fill=blue] (O-2) at (6,0.5) {};
            \node[anchor=west] at (O-2.east) {$Y_{1,w}$};

            \node (O-dots) at (6,-0.5) {$\vdots$};

            \node[circle, draw, minimum size=0.3cm, fill=blue] (O-3) at (6,-1.5) {};
            \node[anchor=west] at (O-3.east) {$Y_{N,w}$};

            \foreach \i in {1,...,5} {
                \foreach \j in {1,...,10} {
                    \draw[->] (I-\i) -- (H1-\j);
                }
            }

            \foreach \i in {1,...,10} {
                \foreach \j in {1,...,10} {
                    \draw[->] (H1-\i) -- (H2-\j);
                }
            }

            \foreach \i in {1,...,10} {
                \draw[->] (H2-\i) -- (O-1);
                \draw[->] (H2-\i) -- (O-2);
                \draw[->] (H2-\i) -- (O-3);
            }
        \end{tikzpicture}
    \caption{Schematic of the neural-network architecture.}
    \label{NN_diagram}
\end{figure}
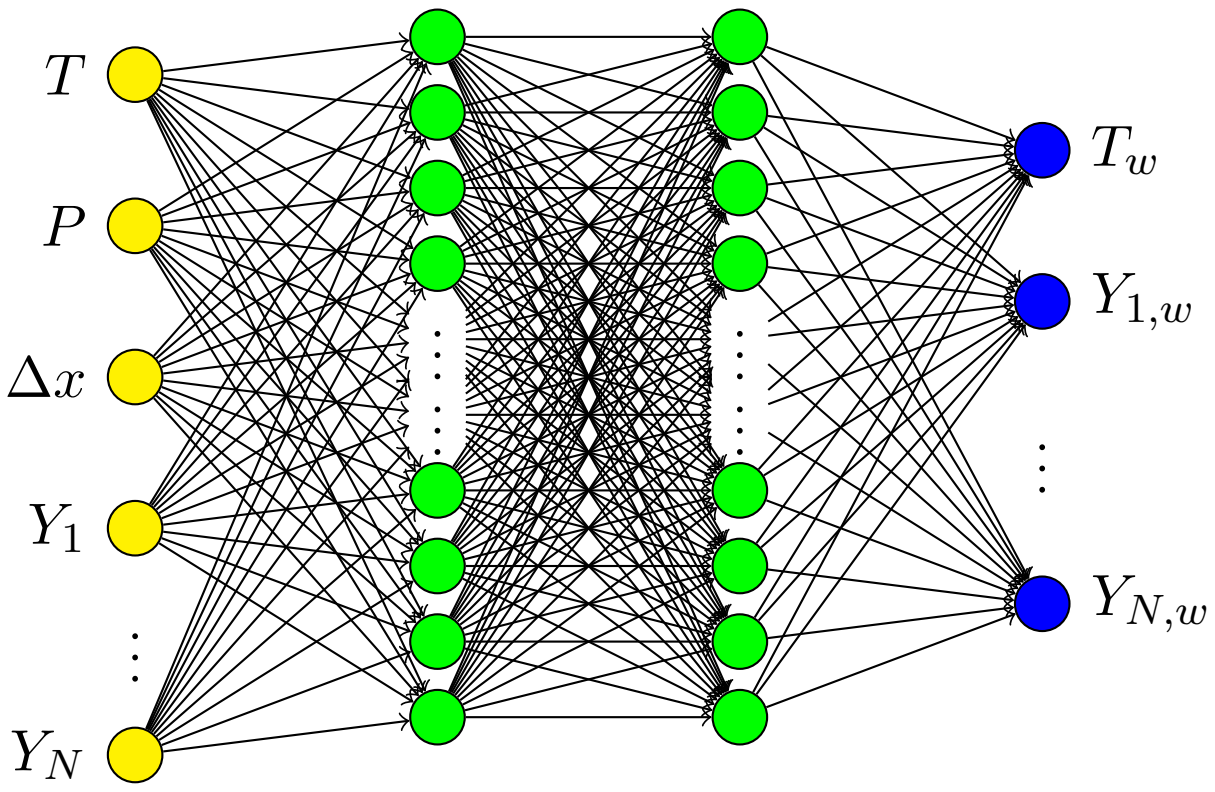

Compact NN surrogates are trained to replace the iterative nonlinear solve required by Equations~(\ref{eqn:solid_system}--\ref{eqn:solid_newton}).
All NNs use the shared architecture and training configuration summarized in Table~\ref{NN_configuration} and shown in Fig.~\ref{NN_diagram}.
The network maps the near-wall fluid state $y$ to the interfacial solution $y_b$. At each wall face, $y$ is sampled a distance $\Delta x$ from the surface and represented in mass-fraction space as $y^{(m)}=[T,P,\Delta x,Y_1,\ldots,Y_{21}]^{\mathsf{T}}$. Sampling at a finite offset implicitly incorporates near-wall gradient information without supplying the full state gradient. The corresponding boundary target is $y_b^{(m)}=[T_w,Y_{1,w},\ldots,Y_{21,w}]^{\mathsf{T}}$. Although the nonlinear system is solved in concentration space, its solutions are converted to mass fractions for NN training. This representation permits enforcement of $Y_i\geq0$ and $\sum_iY_i=1$ and, with componentwise standardization, produces better predictions than training directly in concentration space. The standardized input and target are denoted by $\widetilde{y}$ and $\widetilde{y}_b$, respectively.

\begin{table}[!htbp]
\centering
\caption{Summary of neural network architecture and training configuration}\label{NN_configuration}
\begin{tabular}{ccccc}
\toprule
Architecture Nodes & Activation Function & Loss & Optimizer & Training \\
\midrule
24-20-40-22 & Sigmoid / linear & Mean-squared error & Adam & 250 epochs \\
\bottomrule
\end{tabular}
\end{table}

At each boundary evaluation, the network predicts the standardized mass-fraction representation of the boundary state, which is then transformed back to the concentration-based state used by the underlying CFD solver:
\begin{align}
    \widehat{\widetilde{y}}_b &= \mathcal{N}_{\theta}(\widetilde{y}),
    \label{eqn:nn_prediction}\\
    \widehat{y}_b &= \mathcal{D}_b\left(\widehat{\widetilde{y}}_b\right),
    \label{eqn:nn_denormalization}
\end{align}
\noindent where $\theta$ contains the trained weights and biases and $\mathcal{D}_b$ reverses the output standardization and converts species mass fractions to concentrations.
Weights are initialized uniformly using Glorot scaling \cite{glorot2010understanding}, and biases are initialized to zero.
For embedded model training, the loss is the mean-squared error (MSE) in standardized output space:
\begin{equation}
    J_{\rm loss} = \frac{1}{22N}\sum_{i=1}^{N}\sum_{j=1}^{22}
    \left(\widetilde{y}_{b,i,j}-\widehat{\widetilde{y}}_{b,i,j}\right)^2,
\end{equation}
\noindent where $N$ is the number of samples. NN optimization uses Adam with a learning rate of $\alpha=10^{-3}$ and sequential updates~\cite{kingma2014adam}.
For in-situ NN training there is no held-out validation partition.

\begin{figure}[!htbp]
    \centering
    \includegraphics[width=0.99\textwidth]{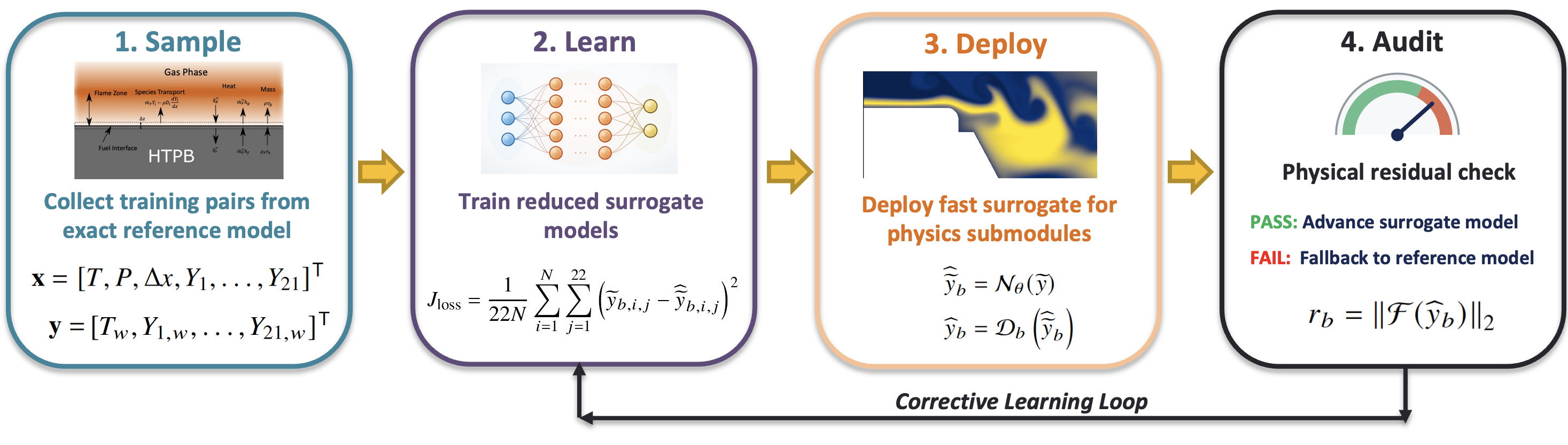}
    \caption{In-situ NN workflow for sampling the reference boundary model, training and deploying the surrogate, and auditing predictions with the physical residual.}
    \label{insitu_workflow}
\end{figure}

Figure~\ref{insitu_workflow} summarizes the in-situ sampling, training, inference, fallback, and retraining workflow. Each calculation begins from the same CFD restart and independently collects physics-based wall states every 1000 steps for 50 sampling times (94 fuel-wall faces provide 4700 initial training samples). Samples are gathered across Message Passing Interface (MPI) ranks and the root rank trains the network (Table~\ref{NN_configuration}). Once trained, the model parameters and normalization statistics are broadcast before all ranks transition collectively to inference.

Once deployed, every predicted boundary state is first checked for finite values, a valid temperature, and nonnegative species fractions. Invalid candidates fall back immediately to the nonlinear model. When residual-guided adaptation is enabled, every valid candidate is screened using the physical interface residual:
\begin{equation}
r_b=\left\|\mathcal{F}(\widehat{y}_b)\right\|_2,
\label{eqn:greedy_residual}
\end{equation}
where $\mathcal{F}(\widehat{y}_b)=[F_1(\widehat{y}_b),\ldots,F_{n_s}(\widehat{y}_b),G(\widehat{y}_b)]^{\mathsf{T}}$ contains the species and energy-flux residuals from Equations~\eqref{eqn:solid_species} and \eqref{eqn:solid_energy}.
All components are evaluated using the solver's internally nondimensionalized variables.
If $r_b$ is nonfinite or exceeds a specified tolerance, the candidate is rejected, and the nonlinear state is applied to the current CFD update.
The tolerances $\varepsilon_r=10^{-4}$, $3\times10^{-4}$, $10^{-3}$, and $10^{-2}$ are examined in a residual-tolerance study, and $\varepsilon_r=10^{-3}$ is selected for the production calculations based on the tradeoff between nonlinear fallback and prediction accuracy.

Optional retraining begins after at least 100 audited rejected samples have accumulated and a specified cooldown period ($\Delta t=0.5$~ms) has elapsed.
Four approximately evenly spaced faces per local wall patch are audited every 1000 steps to identify rejected input-reference pairs for retraining, consistent with residual-guided online adaptation strategies \cite{SCHERDING2025109404,online_adaptive_bases}.
The new training set combines the initial training set with the retained rejected states.
In this work, the network is randomly reinitialized and repeats the full training configuration specified in Table~\ref{NN_configuration} (rather than fine tuning the previous model).

Five calculations are performed using the same initial conditions and solver, differing only in their treatment of the HTPB pyrolyzing-wall closure:
\begin{itemize}[itemsep=0.5em,topsep=0.4em]
    \item \textbf{Baseline:} The nonlinear physics model is solved at every boundary evaluation using the semi-detailed model described by Equations~(\ref{eqn:solid_system}--\ref{eqn:solid_newton}). This case is the physical reference for all accuracy and performance comparisons.

    \item \textbf{\textit{A priori} Q1D NN:} A fixed network pretrained on 360 quasi-one-dimensional (Q1D) opposed-flow flames directly supplies the wall state. The Q1D calculations use Cantera \cite{Cantera} with the same skeletal chemistry mechanism and coupled HTPB wall model over 50/50 $\mathrm{O_2}/\mathrm{N_2}$ oxidizer mass fluxes from 6 to 22~\si{\kilogram\per\meter\squared\per\second}. Ten locations drawn randomly between 10 and 50~$\mu$m from the interface are sampled from each flame, yielding 3600 input-target pairs. The Q1D opposed-flow diffusion flame solver is described in prior work~\cite{DEBOSKEY2026CNF}. This case tests the validity of using a dimensionally reduced training problem for surrogate model generation.
     \item \textbf{Standard NN:} A network trained on the initial training samples collected in-situ which remains fixed after its initial training. This case isolates the performance of a conventional static in-situ surrogate.
    \item \textbf{Greedy NN:} The in-situ network directly supplies wall states, while every prediction is residual-screened and rejected predictions fall back to the nonlinear solution. Periodic audits retain selected rejected states for replay retraining, triggered after 100 rejected samples are accumulated and a cooldown period of 0.5 ms has passed. The term ``greedy'' denotes this residual-selected collection. This case evaluates the full residual-guided in-situ framework as an adaptive surrogate.
    \item \textbf{Preconditioned NN:} The network trained on the same initial in-situ samples provides the initial guess for the nonlinear wall-state solve described by Equations~(\ref{eqn:solid_system}--\ref{eqn:solid_newton}), which is then converged to the reference tolerance. Here, ``preconditioned'' refers to initialization of the nonlinear solve rather than feature normalization or optimizer preconditioning. This case is a strong residual-matched baseline for determining how much acceleration remains when the original interface equations are strictly satisfied~\cite{mcgreivy2024baselines}.
\end{itemize}

\subsubsection{Implementation Notes}

The \textit{A priori} Q1D NN is the only pretrained model.  The input-output pairs are collected from the Q1D model and the NN is trained with TensorFlow in Python \cite{abadi2016tensorflow}.  The trained model is converted into self-contained $C$\texttt{++} inference routines using CodeJeNN \cite{arcities2026codejenn}.

The initial model architecture and hyperparameter sensitivity study is performed within this Python ecosystem, allowing candidate models to be trained and evaluated without repeatedly launching large reacting-flow calculations. Embedded training automates data collection, training, and deployment within the flow solver, but repeated architecture studies and debugging must then be performed inside the large-scale CFD calculation. Decoupled pretraining therefore remains useful during initial model selection, even when the final data collection, training, and deployment are performed in-situ.

The final embedded implementation uses lightweight $C$\texttt{++} forward-pass, backpropagation, loss, and optimizer routines without an external runtime dependency. This design keeps data collection, training, and inference within the CFD executable, avoids transferring simulation data to an external machine-learning framework at runtime, and allows the trained parameters and normalization statistics to be distributed directly across MPI ranks before inference. To maintain speed and efficiency, the NN architecture, layer activations, standardized MSE loss, Adam update, and fixed-size model storage are specified at compile time. At runtime, the user configures the sampling interval and duration, training epochs, learning rate, residual tolerance, audit frequency and coverage, retraining threshold and cooldown period, and retained-sample capacity.

\subsection{Model Problem Description}

\subsubsection{Opposed-Flow Burner}

The in-situ methodology is evaluated in simulations of a solid fuel opposed-flow burner (OFB), which provides a compact configuration for examining coupling between a regressing fuel surface and gas-phase reacting flow \cite{Geipel2024}. The present calculations use the same two-dimensional axisymmetric domain and operating point examined in prior work \cite{DEBOSKEY2026CNF}. The geometry is based on the burner developed by Geipel et al. \cite{Geipel2024}, in which a closed-loop stepper-motor and diode-laser system advances the fuel to maintain a fixed surface position.

\begin{figure}[!htbp]
\centering
\includegraphics[width=0.65\columnwidth]{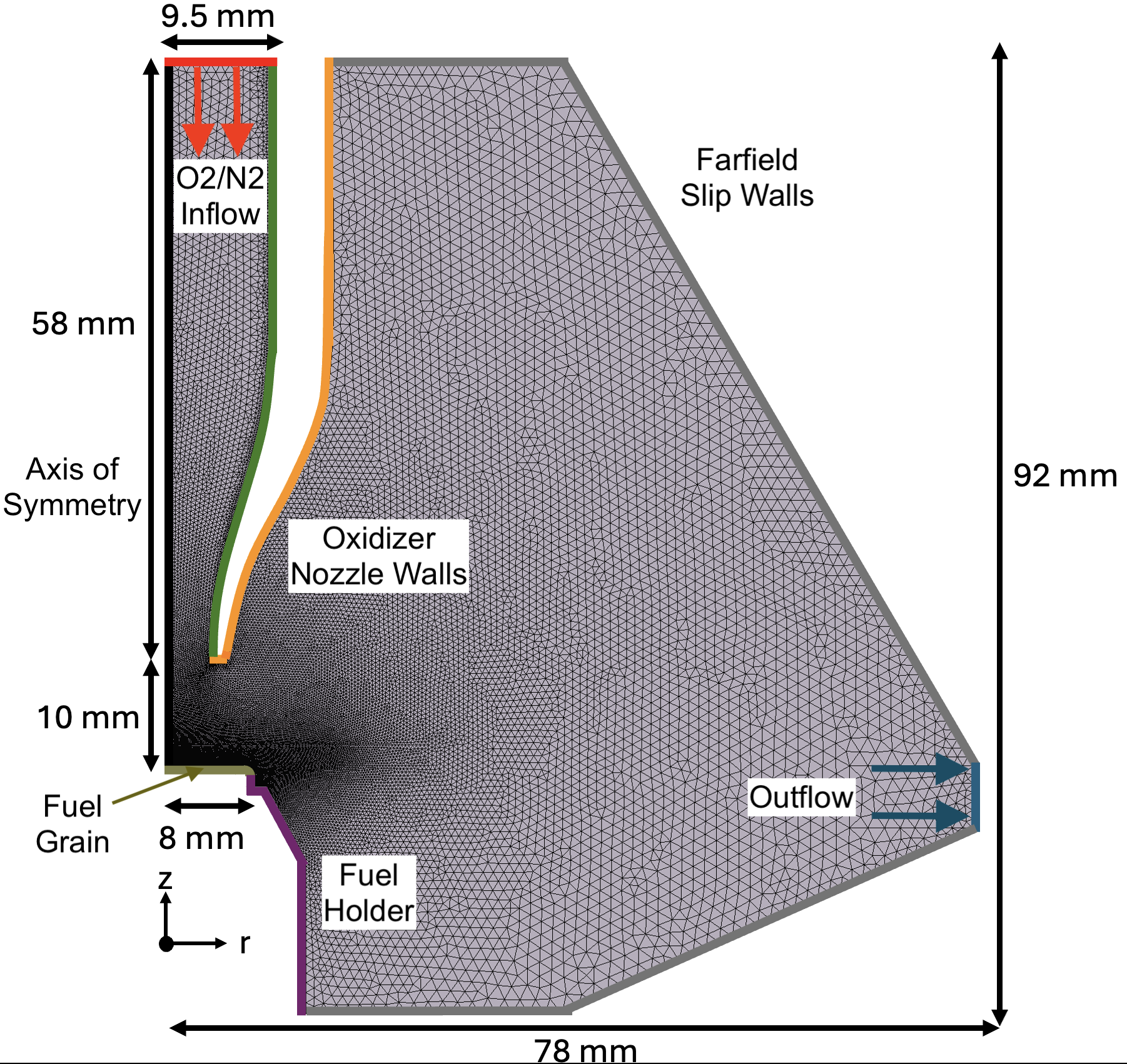}
\caption{Two-dimensional axisymmetric solid fuel opposed-flow burner computational mesh with dimensions and boundary conditions labeled.}
\label{compuational_domain}
\end{figure}

The computational domain and mesh are shown in Fig.~\ref{compuational_domain}, and operating conditions are summarized in Table~\ref{operating_conditions}.  A contoured oxidizer nozzle with an exit diameter of 7.25~mm and lip thickness of 1.59~mm is directed at the fuel surface, separated from the fuel surface by $\Delta z=10$~mm.  All simulations consider an oxidizer inlet at 300~K and 1~atm with a constant mass flux of 15~\si{\kilogram\per\meter\squared\per\second} and a 50/50 $\mathrm{O_2}/\mathrm{N_2}$ composition.
The fuel grain is modeled with a 1-mm rounded edge consistent with the rounding effect seen in experiments. The piston walls holding the solid fuel grain are modeled as isothermal walls at 700~K, the inner nozzle wall is modeled as a slip wall, and the outer nozzle wall is isothermal at 300~K. The domain has a minimum isotropic element spacing of 75~$\mu$m at the fuel grain surface and within the flame region, determined through a grid independence study performed in prior work \citep{DEBOSKEY2025CNF}.
A subsonic outlet is used to maintain pressure within the domain.
The coordinate system has radial coordinate $r$ and axial coordinate $z$ originating at the center of the burning surface of the fuel grain. All cases are initialized from the same restart and sampled for 7.5~ms.

\begin{table}[!htbp]
\centering
\caption{Summary of OFB operating conditions}\label{operating_conditions}
\begin{tabular}{ccccc}
\toprule
$\Delta z$ [mm] & $X_{\mathrm{O_2}}$ & $X_{\mathrm{N_2}}$ & $\dot{m}''_{ox}$ [\si{\kilogram\per\meter\squared\per\second}] & $Re_{D}$  \\
\midrule
10 & 0.50  & 0.50 & 15 & $6.03\times10^3$  \\
\bottomrule
\end{tabular}
\end{table}

The regression rate magnitude, $\dot{z}=\dot{m}''_s/\rho_s$, is reported along with the flame standoff distance, $\ell$, defined using a 650 K temperature threshold as described in previous work \citep{DEBOSKEY2025CNF,DEBOSKEY2026CNF}.  Reported Pearson coefficients are cumulative correlations computed from the first statistical sample through the current output, relative to the Baseline solution.  Regression rate and flame standoff outputs are sampled every 10 and 25~$\mu$s, respectively.
All errors are reported relative to the Baseline using a common relative $L_2$ norm:
\begin{equation}
E_{L_2} =\frac{\left[\int_{\Omega}\left\|q-q_{\mathrm{Baseline}}\right\|^2\,\mathrm{d}\Omega\right]^{1/2}}
{\left[\int_{\Omega}\left\|q_{\mathrm{Baseline}}\right\|^2\,\mathrm{d}\Omega\right]^{1/2}}.
\label{eqn:relative_l2}
\end{equation}

\subsubsection{Solid-Fuel Ramjet}

To evaluate the methodology's generalization to a more challenging flow configuration, simulations are also performed in an SFRJ slab burner geometry.
The SFRJ uses a 2D planar centerline slice of the North Carolina State University backward-facing-step combustor examined in prior work \cite{rdeboskeyaiaaj2026,DeBoskey16022026}. A 25.4-mm-high inlet feeds a 152.4-mm-long fuel surface downstream of a 6.35-mm step. Heated, non-vitiated air enters at $Ma=0.165$, a total pressure of 238~kPa, a total temperature of 550~K, and a mass flow rate of 79~g/s. The imposed velocity profile has a 9-mm boundary-layer thickness, while the thermal profile spans 500--550~K. Combustor walls are no-slip and isothermal at 500~K, and a pressure-controlled subsonic outlet replaces the experimental choked nozzle. The mesh contains approximately 568,000 elements with a minimum fuel-surface spacing of 18.9~$\mu$m, determined through a grid sensitivity study \cite{rdeboskeyaiaaj2026}.  The fuel grain uses the same pyrolysis boundary condition, and gas-phase chemistry is modeled using the 21-species skeletal mechanism.
The SFRJ comparison uses the identical Baseline, Standard NN, Greedy NN, and Preconditioned NN treatments defined above.  Results compare matched wall and plane outputs over a common 3~ms interval.

\section{Results}\label{sec3}

\subsection{Computational Performance}

Single-thread performance is measured using 5000 distinct wall states evaluated on one central processing unit (CPU) thread and is assessed relative to the baseline solver.
The NN-preconditioned variant retains the same solver and convergence tolerance, isolating the benefit of an improved initial guess and providing a stronger baseline for the NN surrogate \cite{mcgreivy2024baselines}. Table~\ref{single_thread} compares the single-threaded boundary-call cost. Overall, direct inference reduces the mean cost from 425 to 1.75~$\mu$s, corresponding to a $243\times$ speedup. NN preconditioning reduces the mean cost to 243~$\mu$s by approximately halving the required Newton iterations, providing a smaller $1.75\times$ speedup while preserving the nonlinear convergence criterion.

\begin{table}[!htbp]
\centering
\caption{Single-threaded CPU timing for the pyrolysis boundary conditions. Speedup is relative to the mean Newton cost.}\label{single_thread}
\begin{tabular}{lccc}
\toprule
Model & Mean [$\mu$s] & Standard deviation [$\mu$s] & Speedup \\
\midrule
Newton & 425 & 49.1 & -- \\
Direct NN & 1.75 & 1.21 & \textbf{$243\times$} \\
NN-preconditioned Newton & 243 & 32.4 & \textbf{$1.75\times$} \\
\bottomrule
\end{tabular}
\end{table}

\begin{figure}[!htbp]
    \centering
    \begin{subfigure}[t]{0.49\textwidth}
        \centering
        \includegraphics[width=\linewidth]{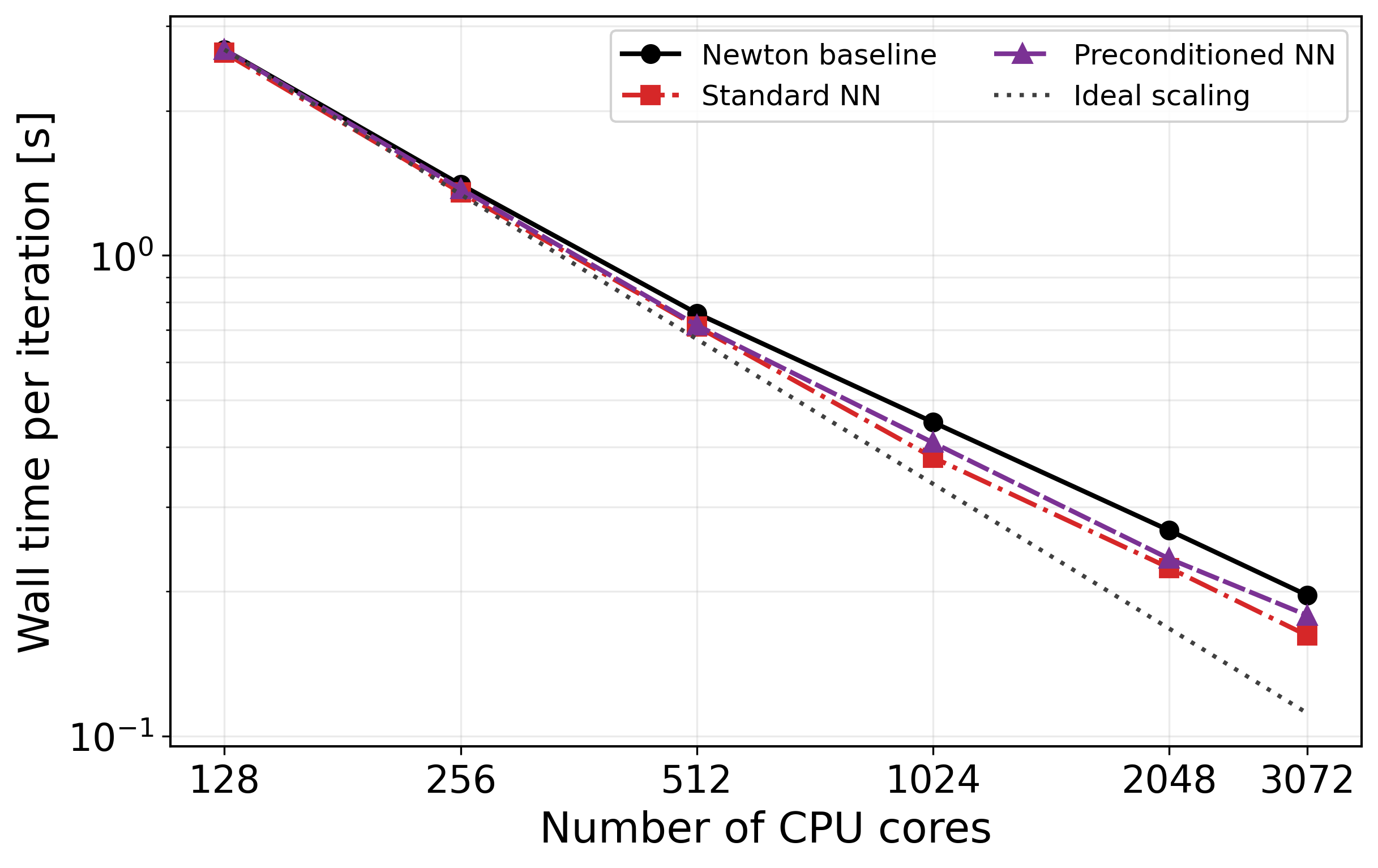}
        \caption{Two-dimensional CPU}
    \end{subfigure}
    \hfill
    \begin{subfigure}[t]{0.49\textwidth}
        \centering
        \includegraphics[width=\linewidth]{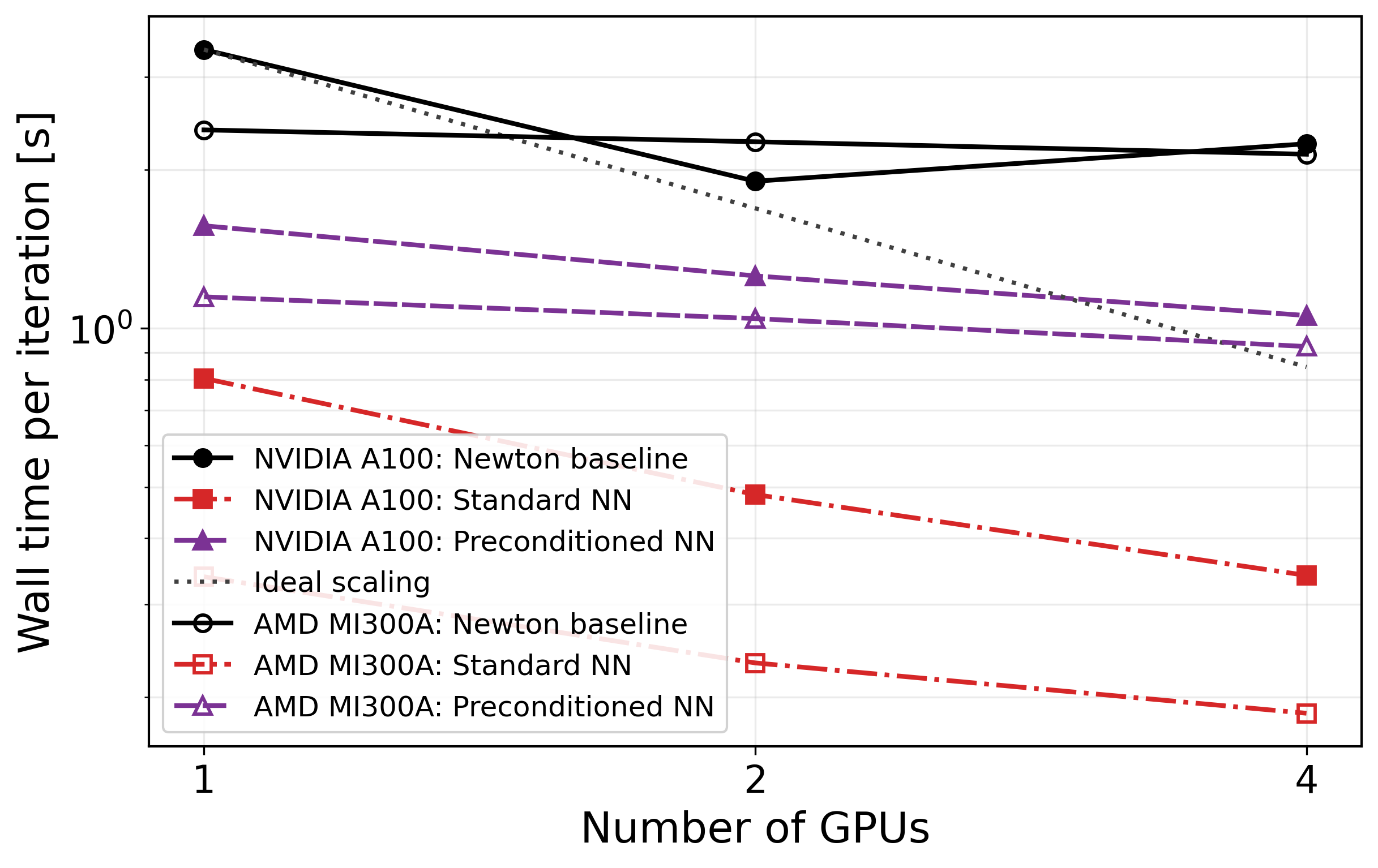}
        \caption{Two-dimensional GPU}
    \end{subfigure}

    \medskip

    \begin{subfigure}[t]{0.49\textwidth}
        \centering
        \includegraphics[width=\linewidth]{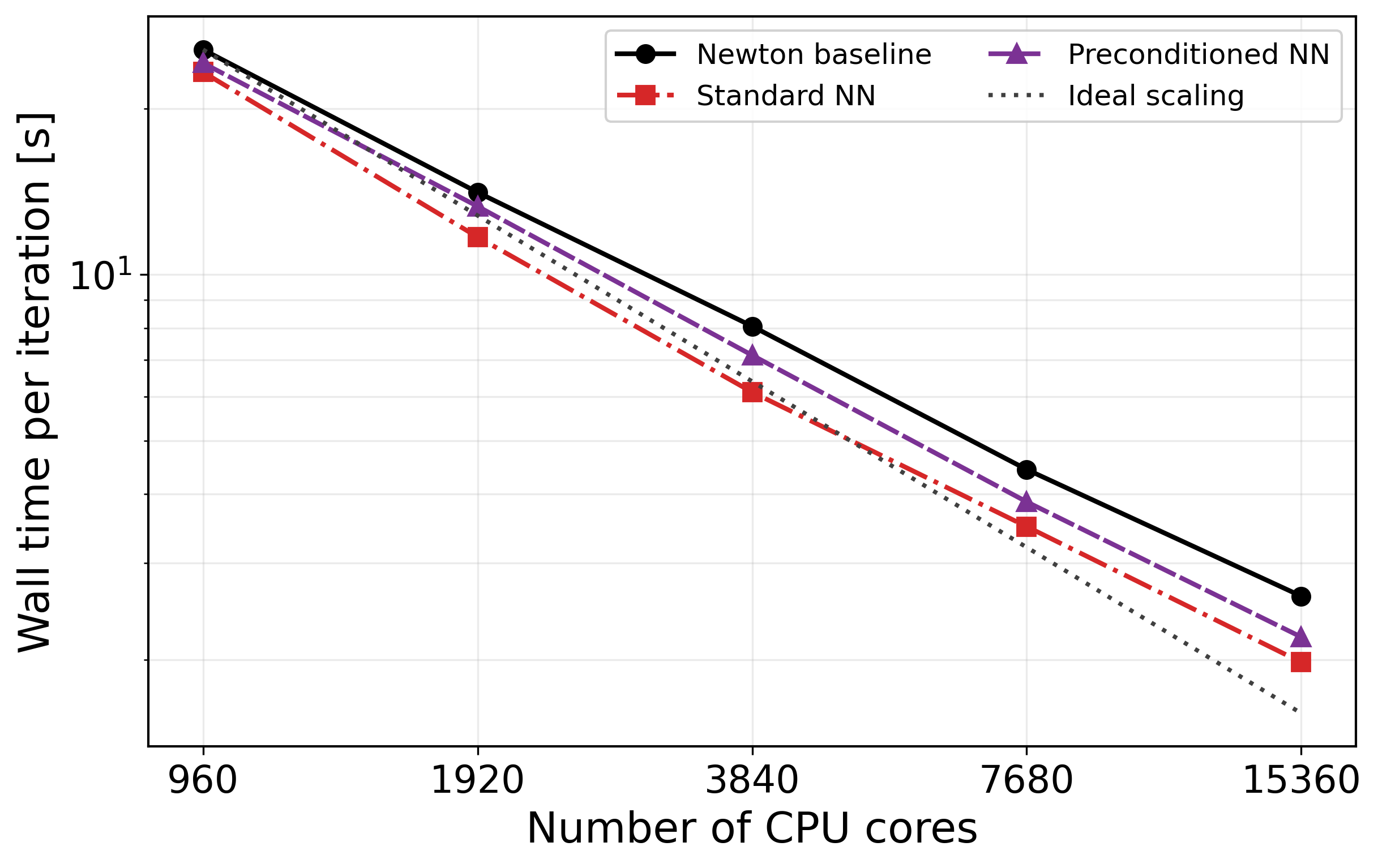}
        \caption{Three-dimensional CPU}
    \end{subfigure}
    \hfill
    \begin{subfigure}[t]{0.49\textwidth}
        \centering
        \includegraphics[width=\linewidth]{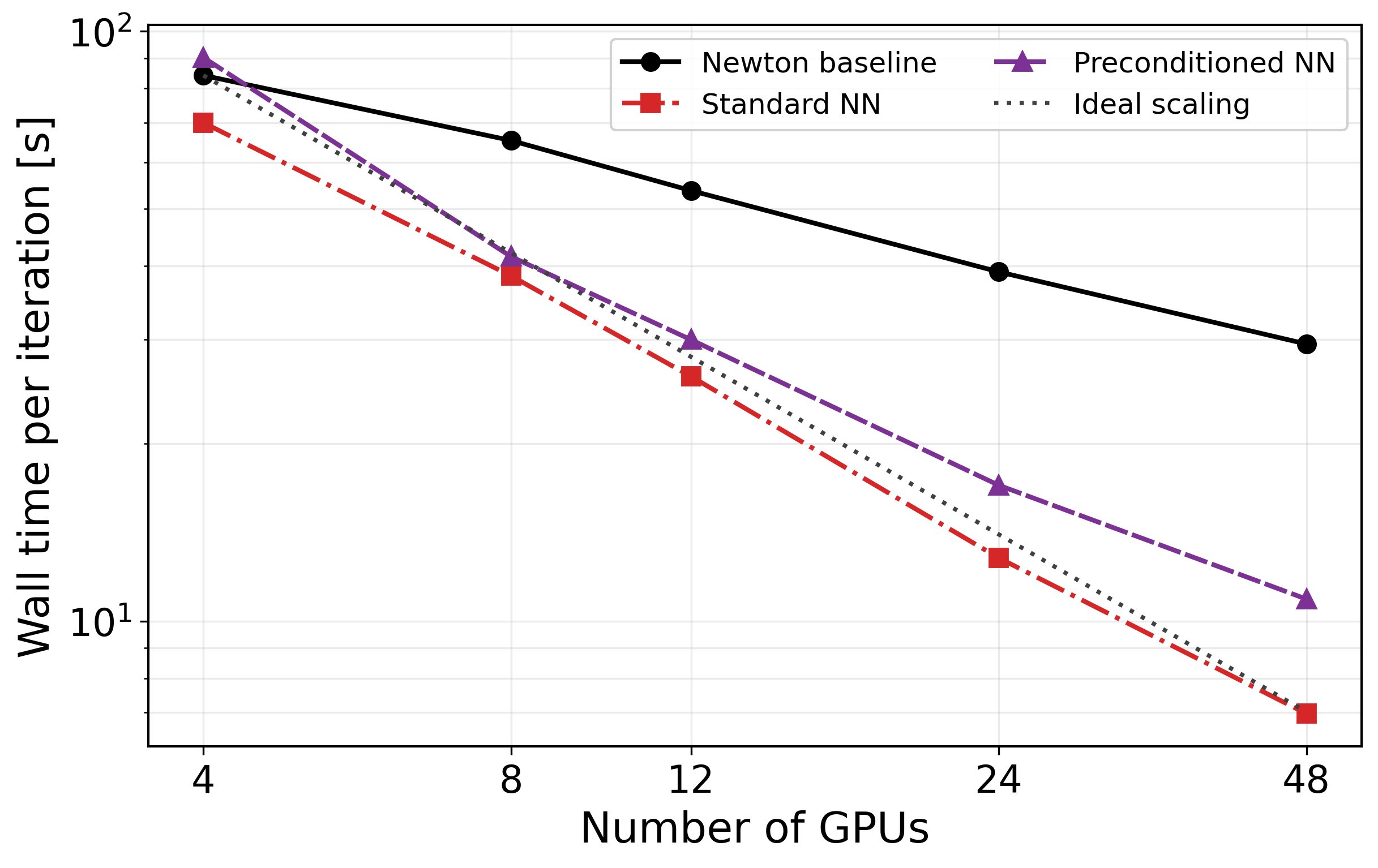}
        \caption{Three-dimensional GPU}
    \end{subfigure}
    \caption{CPU and GPU performance scaling for the two- and three-dimensional OFB calculations.}
    \label{performance_scaling}
\end{figure}

A scaling study is then performed to determine wall time per solver iteration after model deployment.
Two-dimensional CPU timings use AMD EPYC 7702 processors, while GPU timings use NVIDIA A100 and AMD MI300A accelerators. Three-dimensional timings are captured using a companion three-dimensional OFB domain spanning half the azimuthal extent, $\theta\in[0,\pi]$ and using the same 15~\si{\kilogram\per\meter\squared\per\second} operating point and underlying reacting solver.  Additional details of the three-dimensional domain are provided in Ref.~\cite{DEBOSKEY2027RAYTRACING}.  Three-dimensional timings are measured over 4--48 NVIDIA A100 accelerators.

Figure~\ref{performance_scaling} compares CPU and GPU scaling for the three boundary treatments. The CPU calculations scale similarly, and direct inference provides a modest reduction in overall wall time. In contrast, the GPU benefit increases with processor count. For the two-dimensional A100 calculation, direct inference is $4.2\times$ faster than Newton on one GPU and $6.6\times$ faster on four GPUs; the speedup reaches $11.5\times$ on four MI300A GPUs. In the larger three-dimensional A100 calculation, the direct-NN speedup increases from $1.2\times$ at four GPUs to $4.2\times$ at 48 GPUs, whereas the NN-preconditioned Newton reaches $2.7\times$ at 48 GPUs.

The NN-preconditioned calculation provides a residual-matched baseline for quantifying acceleration \cite{mcgreivy2024baselines}. Using the NN prediction as the initial guess halves the number of Newton iterations from approximately four to two while retaining the baseline nonlinear tolerance. An additional timing study shows that the GPU wall time for direct NN inference is within 10\% of a non-pyrolysis timing floor that uses a constant gas inflow. This indicates that direct NN inference removes nearly all additional wall time associated with the nonlinear boundary solve. Plausible contributors to the nonlinear-solve cost include register pressure and spilling, increased memory traffic, and warp divergence during the iterative solve.

\subsection{Neural-Network Training}

\begin{figure}[!htbp]
    \centering
    \begin{subfigure}[t]{0.49\textwidth}
        \centering
        \includegraphics[width=\linewidth]{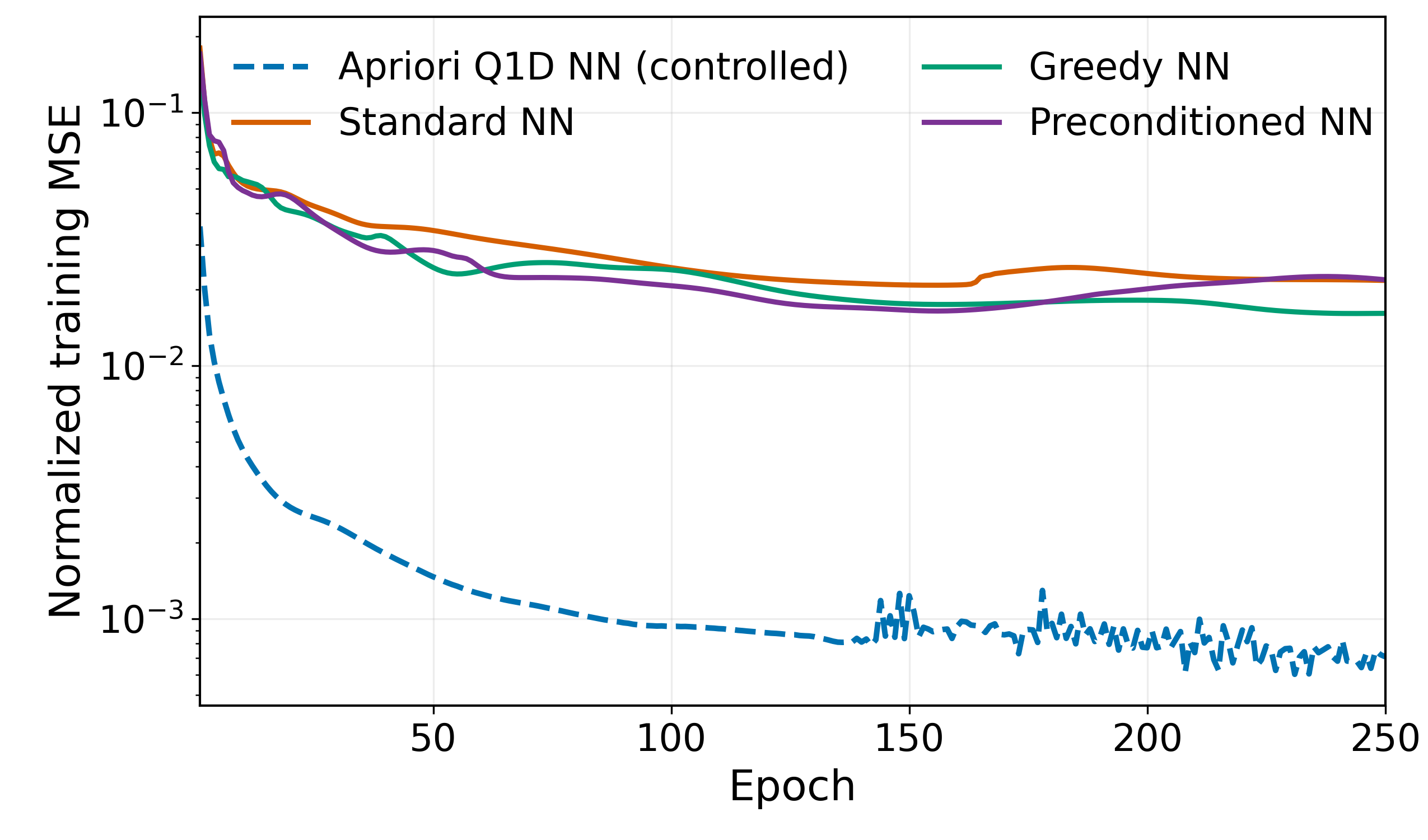}
        \caption{Initial NN training}
    \end{subfigure}
    \hfill
    \begin{subfigure}[t]{0.49\textwidth}
        \centering
        \includegraphics[width=\linewidth]{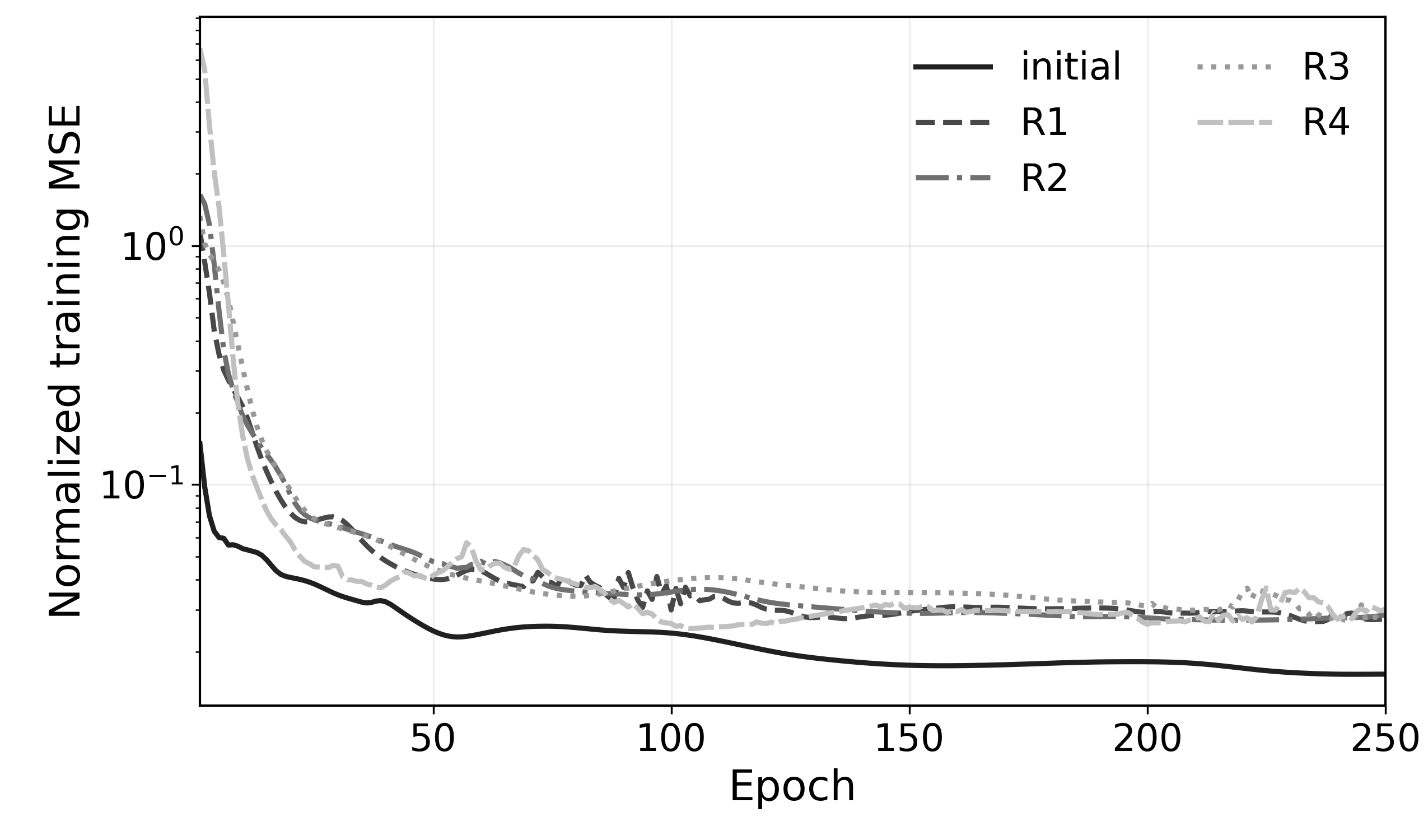}
        \caption{Greedy NN retraining}
    \end{subfigure}
    \caption{Normalized MSE training loss for (a) initial NN training calculations and (b) residual-guided Greedy NN retraining events.}
    \label{NN_losses}
\end{figure}

\begin{figure}[!htbp]
    \centering
    \begin{subfigure}[t]{0.49\textwidth}
        \centering
        \includegraphics[width=\linewidth]{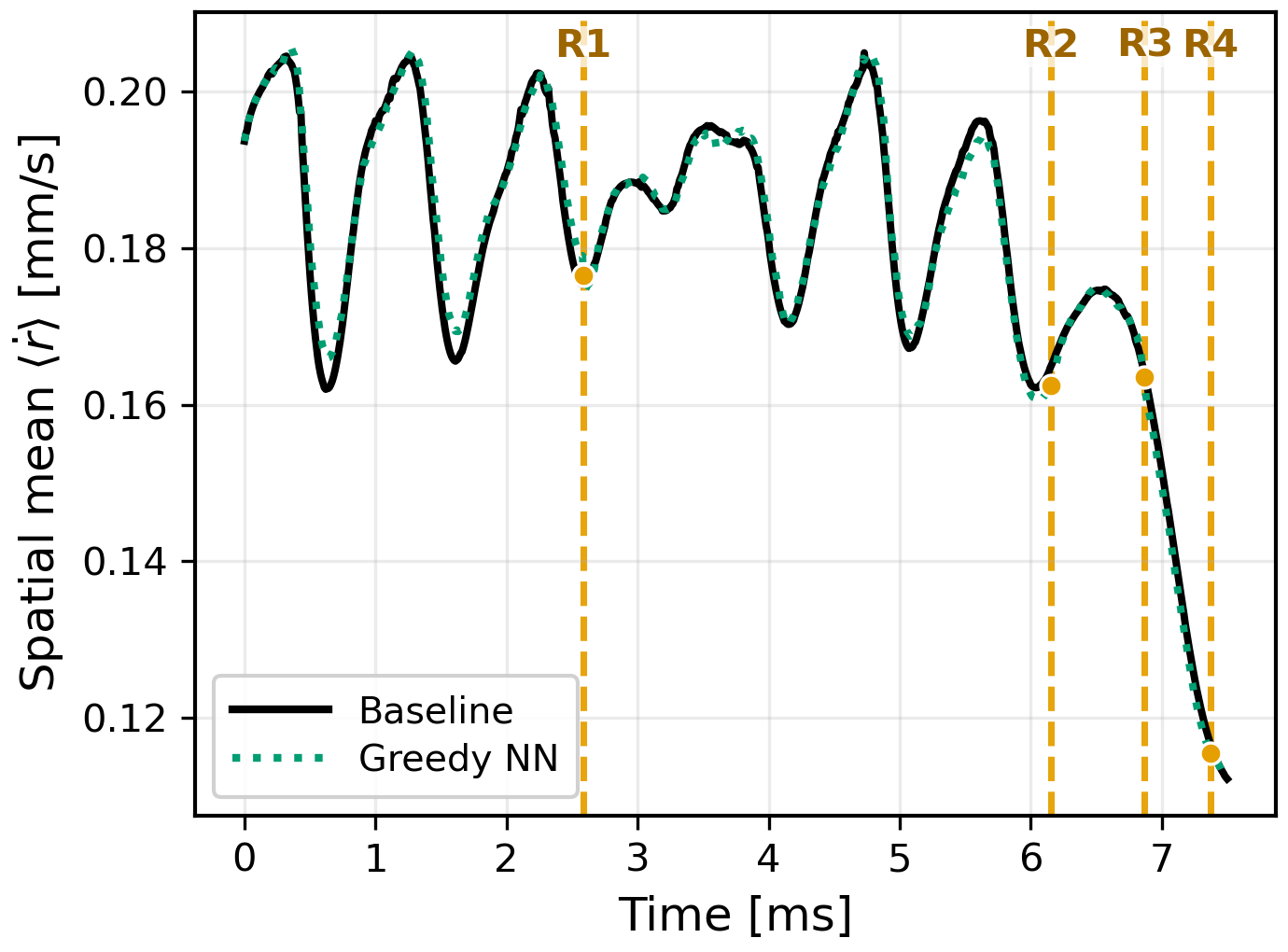}
        \caption{Regression rate history}
    \end{subfigure}
    \hfill
    \begin{subfigure}[t]{0.49\textwidth}
        \centering
        \includegraphics[width=\linewidth]{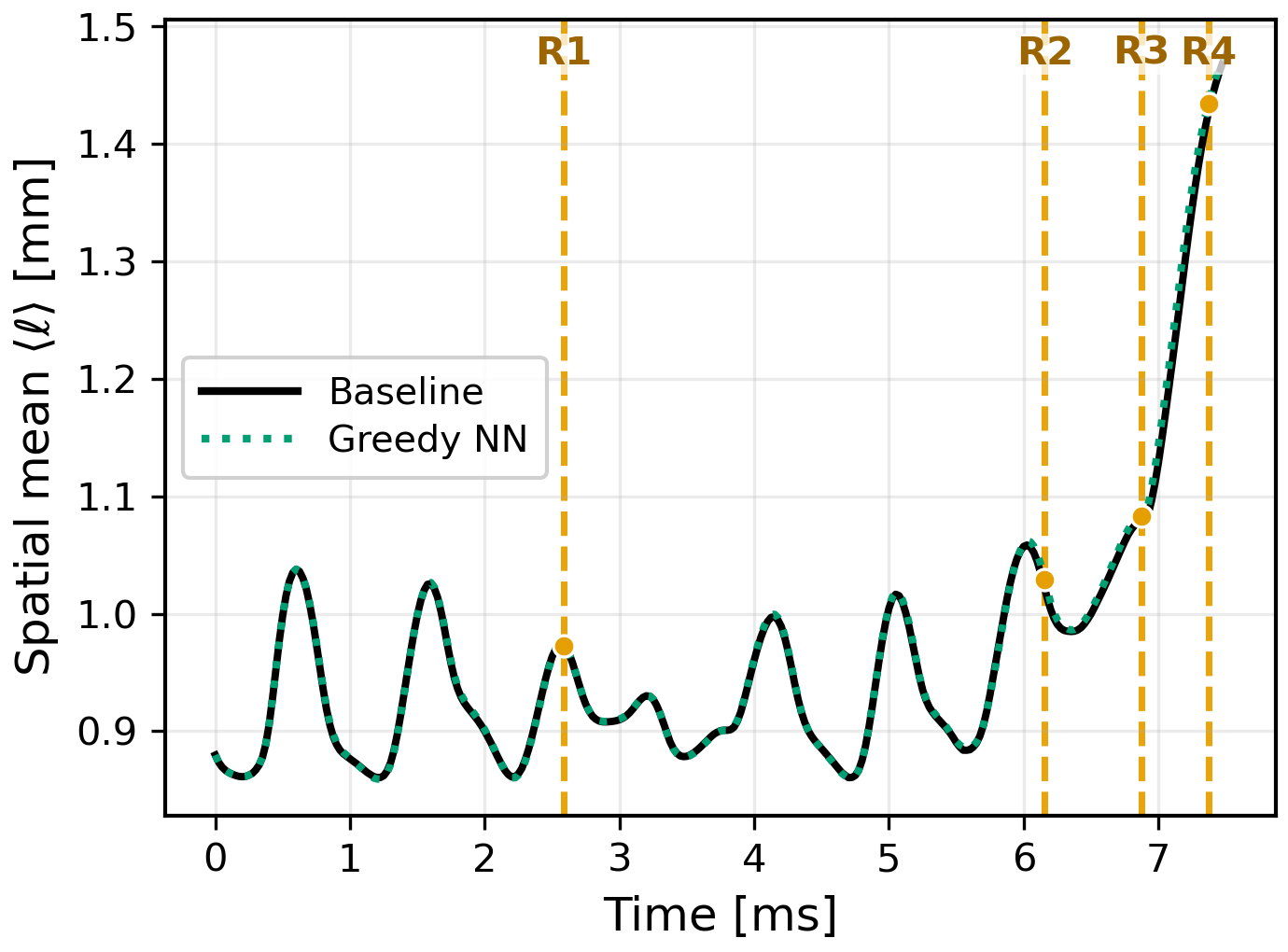}
        \caption{Flame standoff history}
    \end{subfigure}
    \caption{Greedy-NN retraining events superimposed on regression rate and flame standoff histories.}
    \label{greedy_retraining}
\end{figure}

Figure~\ref{NN_losses} compares the normalized MSE training loss for the initial models and Greedy NN across four retraining events. The Standard, Greedy, and Preconditioned calculations independently collect 4700 LES samples and train from random initialization for 250 epochs. All three models reach similar minimum losses around 0.018. The \textit{a priori} Q1D model is trained on 3600 clean Q1D samples using the same architecture, standardization, optimizer, and training duration.  The controlled Q1D calculation reaches a lower minimum loss of $6.0\times10^{-4}$, indicating that the dimensionally reduced training space is easier to fit.  As shown below, this lower training loss does not correspond to improved accuracy in the two-dimensional LES.
For all models, the near-wall sampling compresses the relevant training space and allows for the relatively small neural network architecture. Because inputs are taken from the element directly adjacent to the boundary, the relationship between the gas state and wall state is only weakly nonlinear. The difficulty is mainly in capturing the entire chemical state, which spans several orders of magnitude and is regularized using the mass-fraction representation and componentwise standardization.

Figure~\ref{NN_losses}(b) shows the residual-guided Greedy NN retraining events.
At each event, the network is randomly reinitialized and trained for 250 epochs using the initial training set and residual-rejected states rather than fine-tuning the preceding model. As the state space within the training dataset increases in size and complexity, the retraining loss generally gets larger (from 0.02 to 0.03).
Because the embedded trainer does not use a held-out validation partition, these values quantify fitting of the collected states rather than model generalization.

The four retraining events (denoted R1-R4) occur at 2.6, 6.2, 6.9, and 7.4~ms and are shown relative to the regression rate and flame standoff histories in Fig.~\ref{greedy_retraining}. The three closely spaced retraining events after 6~ms occur as the evolving flow states move beyond the region represented by the initial training data. The large increase in flame standoff (and corresponding drop in regression rate) is consistent with periodic shedding of large vortices from the nozzle lip propagating across the fuel grain and perturbing the flame \citep{DEBOSKEY2025CNF,DEBOSKEY2026CNF}. Over the entire simulation, the periodic audit evaluates 5800 selected faces and has an audited rejection rate of 8.2\% ($\approx$ 475 rejected face states), largely controlled by the residual threshold. Each rejected audited state is replaced by the nonlinear solution, and the corresponding input-reference pair is retained for the next eligible retraining event, triggered after meeting 100 collected states and a cooldown period of 0.5~ms.  These values were chosen heuristically to balance cost, ensuring a sufficient batch of novel states was collected to prevent redundant back-to-back retraining.

\FloatBarrier
\subsection{Residual Tolerance and NN Initialization}
\label{sec:robustness}

\begin{figure}[!htbp]
    \centering
    \begin{subfigure}[t]{0.32\textwidth}
        \centering
        \includegraphics[width=\linewidth]{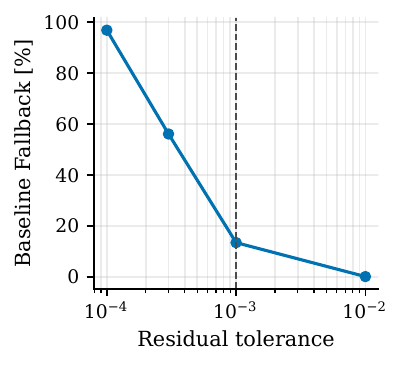}
        \caption{Audited nonlinear fallback}
    \end{subfigure}
    \hfill
    \begin{subfigure}[t]{0.32\textwidth}
        \centering
        \includegraphics[width=\linewidth]{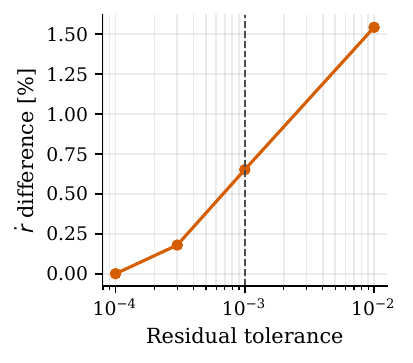}
        \caption{Regression-profile difference}
    \end{subfigure}
    \hfill
    \begin{subfigure}[t]{0.32\textwidth}
        \centering
        \includegraphics[width=\linewidth]{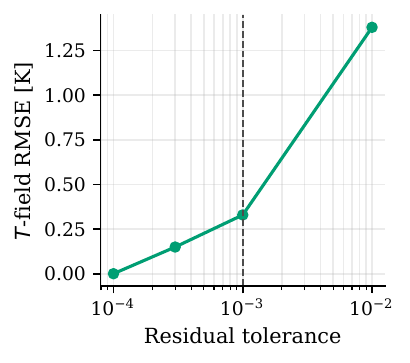}
        \caption{Temperature-field RMSE}
    \end{subfigure}
    \caption{OFB residual tolerance fallback and prediction accuracy comparison. The dashed line denotes the selected $10^{-3}$ production tolerance.}
    \label{fig:tolerance_tradeoff}
\end{figure}

An additional residual tolerance study is performed to determine the relationship between NN fallback and prediction accuracy. Four tolerances are evaluated from the same restart for 1 ms of sampling, with 1200 audited faces per case. Figure~\ref{fig:tolerance_tradeoff} compares each calculation against the strict $10^{-4}$ internal reference. The $10^{-4}$ case rejects 96.83\% of audited faces, resulting in near universal fallback to the nonlinear model. Increasing the tolerance to $10^{-3}$ reduces the fallback rate to 13.42\%, while maintaining a regression-profile relative $L_2$ difference of 0.652\%, a field-temperature root-mean-square error (RMSE) of 0.329~K, and a velocity-vector relative $L_2$ difference of 0.101\%. At $10^{-2}$, the residual guard is nearly inactive (0.083\% fallback) and produces the largest regression-profile difference (1.543\%) and temperature RMSE (1.380~K). Based on these results, $10^{-3}$ is selected to retain an active residual guard without requiring excessive nonlinear fallback.

A controlled seed study is then performed to evaluate sensitivity to NN initialization. Three NNs are independently trained from scratch using $\varepsilon_r=10^{-3}$ and advanced for the full 7.5~ms sampling duration, with statistics summarized in Table~\ref{tab:seed_robustness}.
The coefficients of variation are 0.0908\% for mean regression rate and 0.294\% for mean flame standoff, showing that the integral predictions are largely insensitive to the tested initializations. Interestingly, the audited fallback rate varies from 20.24\% to 25.33\%, with $\pm$ 2 retraining events. This indicates that the internal NN fallback and retraining path is more seed dependent than the resulting integral predictions. The local time-averaged fields show more variability, with maximum pairwise differences of 0.741\% for the regression profile, 17.43~K for the temperature-field RMSE, and 2.308\% for the velocity-vector relative $L_2$ norm.

\begin{table}[!htbp]
\centering
\caption{Long-duration OFB results for three controlled NN initialization seeds. The fallback percentage is the fraction of audited faces rejected by the $10^{-3}$ residual criterion.}\label{tab:seed_robustness}
\small
\begin{tabular}{lccc}
\toprule
Seed & Regression rate [mm/s] & Flame standoff [mm] & Fallback [\%] \\
\midrule
1 & 0.179551 & 0.970580 & 20.53 \\
2 & 0.179876 & 0.971019 & 25.33 \\
3 & 0.179733 & 0.975737 & 20.24 \\
\midrule
Mean & 0.179720 & 0.972445 & 22.03 \\
CV [\%] & 0.0908 & 0.2940 & 12.96 \\
\bottomrule
\end{tabular}
\end{table}

Lastly, the physical residual is also compared directly against the boundary-state error using 400 paired NN and nonlinear reference samples. There is a strong relationship between the residual norm and wall-temperature error, with Pearson $r=0.9981$. However, the relationship is smaller for the species errors, with Pearson $r\approx0.2-0.7$. Thus, the residual provides an effective acceptance criterion for wall-temperature error, but is not uniformly sensitive to the species errors.

\FloatBarrier
\subsection{Prediction Accuracy}

\begin{figure}[!htbp]
    \centering
    \begin{subfigure}[t]{0.49\textwidth}
        \centering
        \includegraphics[width=\linewidth]{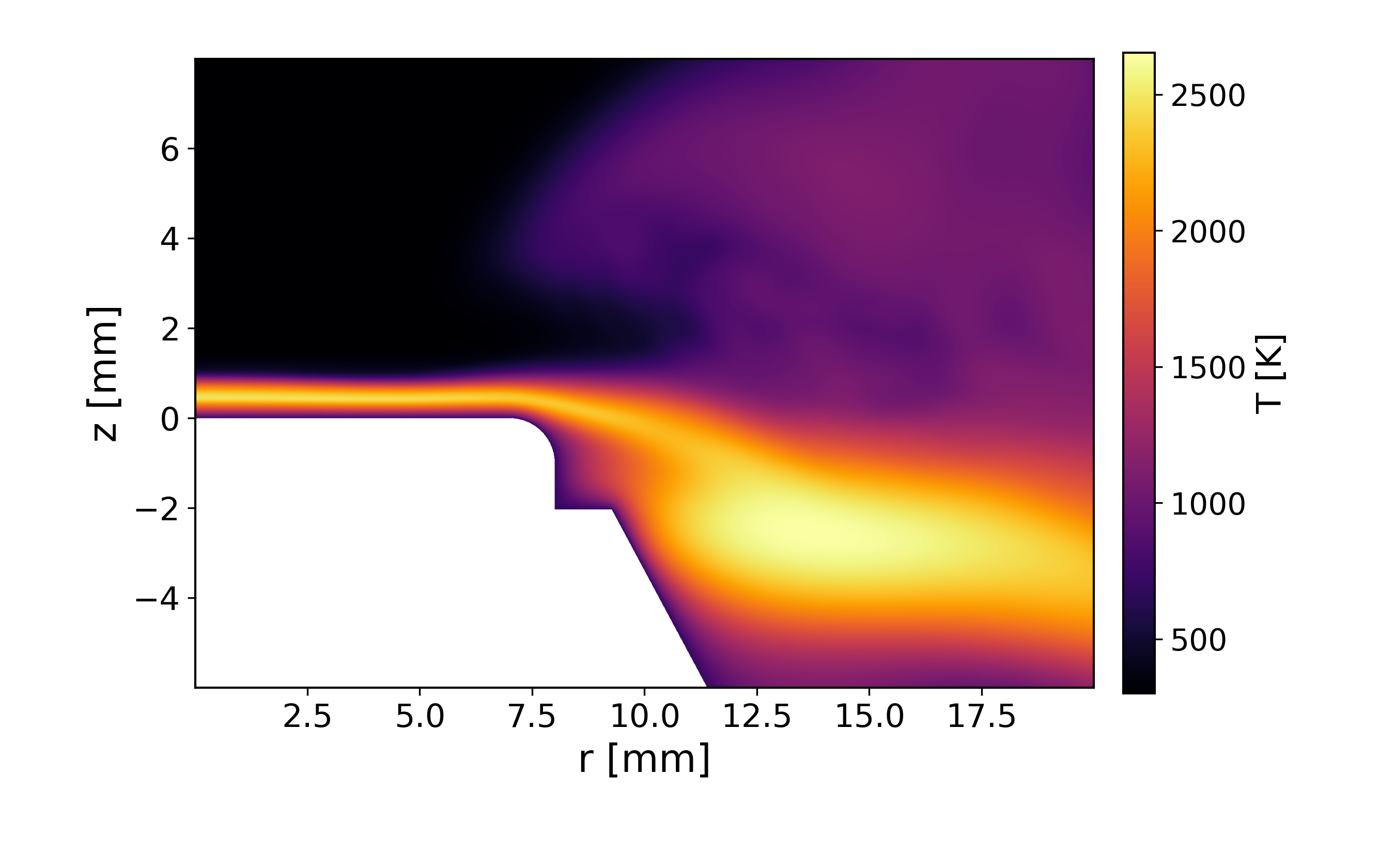}
        \caption{Baseline $T$}
    \end{subfigure}
    \hfill
    \begin{subfigure}[t]{0.49\textwidth}
        \centering
        \includegraphics[width=\linewidth]{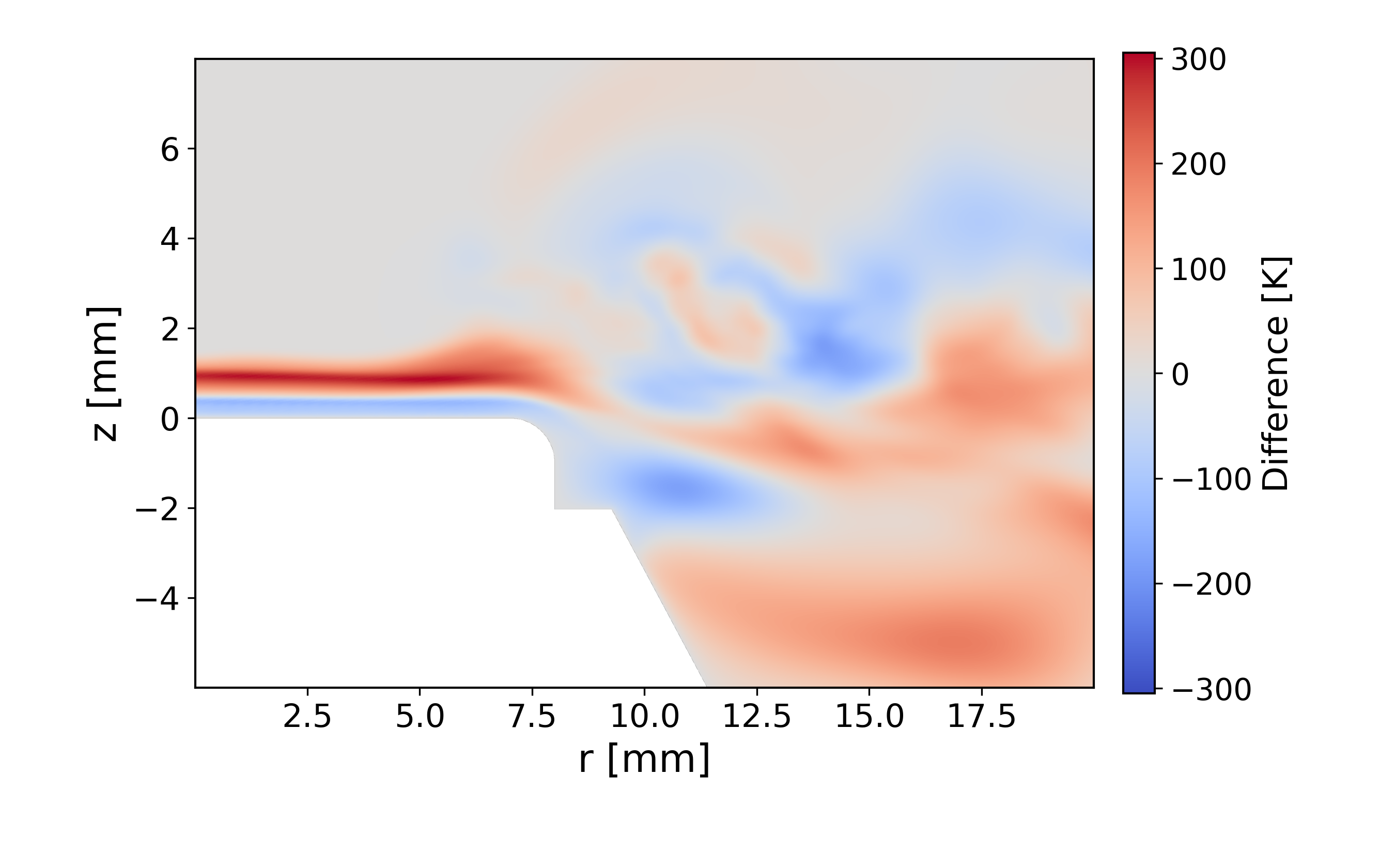}
        \caption{\textit{A priori} Q1D NN $\Delta T$}
    \end{subfigure}

    \medskip

    \begin{subfigure}[t]{0.49\textwidth}
        \centering
        \includegraphics[width=\linewidth]{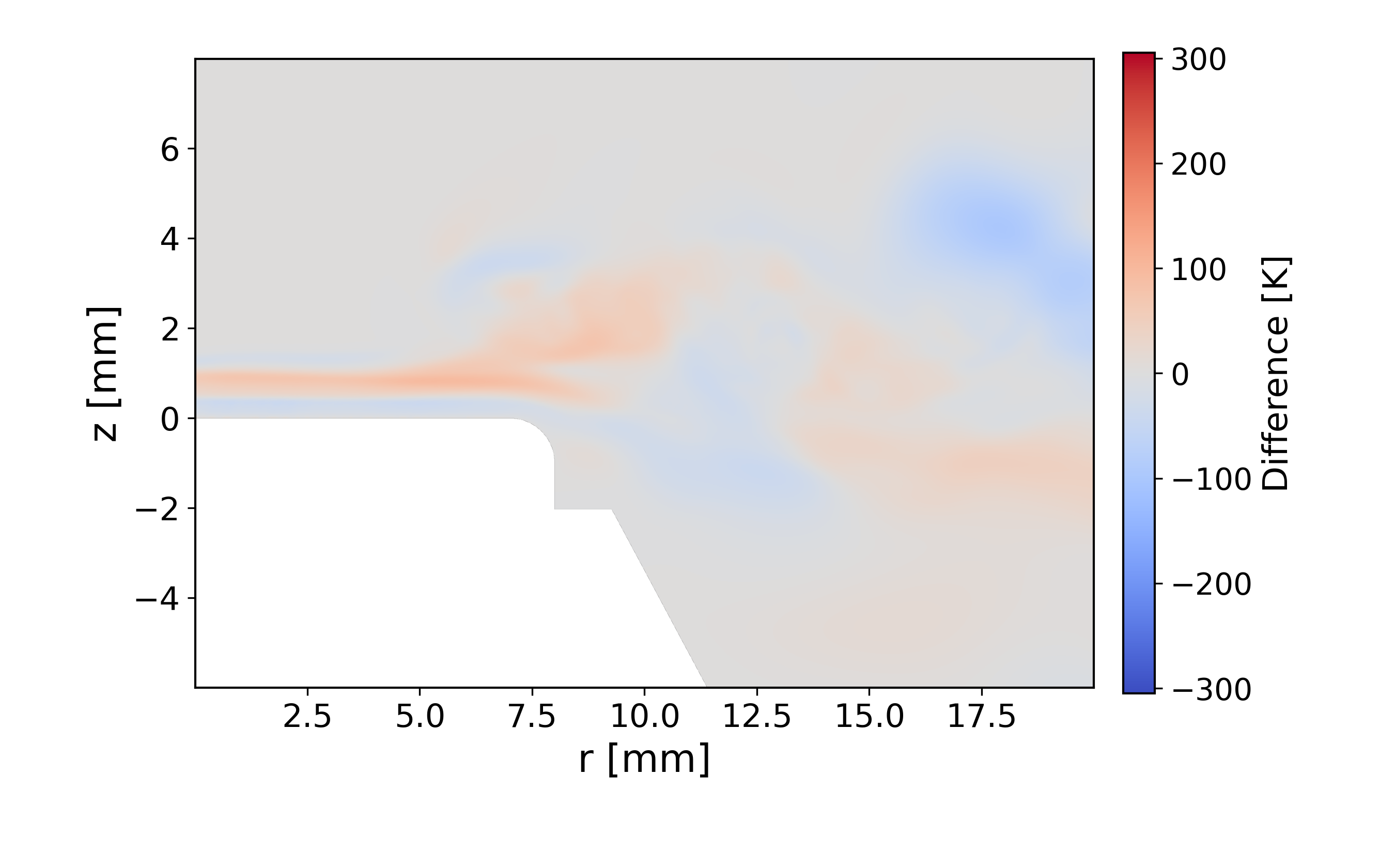}
        \caption{Standard NN $\Delta T$}
    \end{subfigure}
    \hfill
    \begin{subfigure}[t]{0.49\textwidth}
        \centering
        \includegraphics[width=\linewidth]{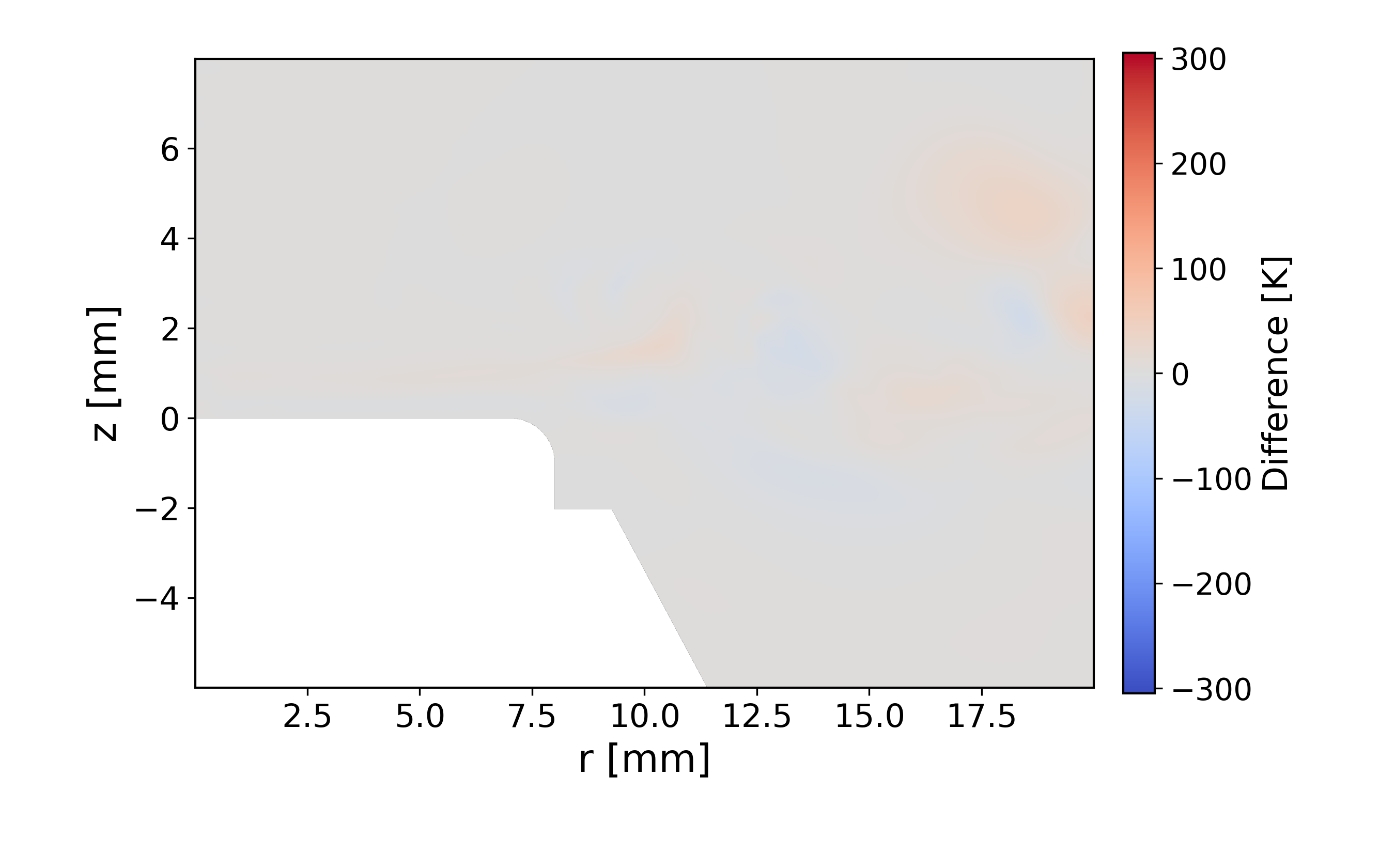}
        \caption{Greedy NN $\Delta T$}
    \end{subfigure}

    \medskip

    \begin{subfigure}[t]{0.49\textwidth}
        \centering
        \includegraphics[width=\linewidth]{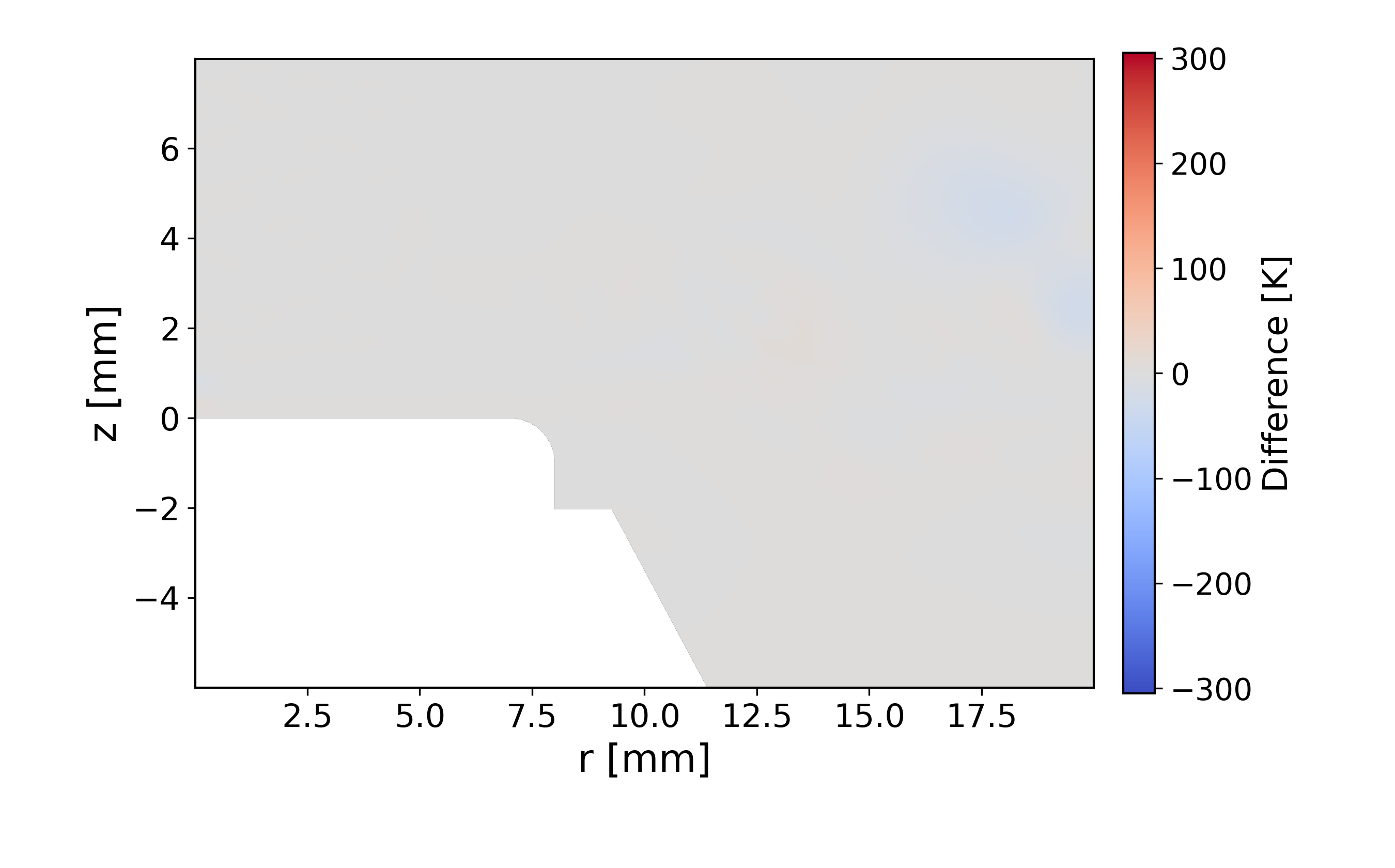}
        \caption{Preconditioned NN $\Delta T$}
    \end{subfigure}
    \caption{Time-averaged Baseline temperature and signed differences between each neural-network case and the Baseline.}
    \label{2DT_temperature}
\end{figure}

\begin{figure}[!htbp]
    \centering
    \begin{subfigure}[t]{0.49\textwidth}
        \centering
        \includegraphics[width=\linewidth]{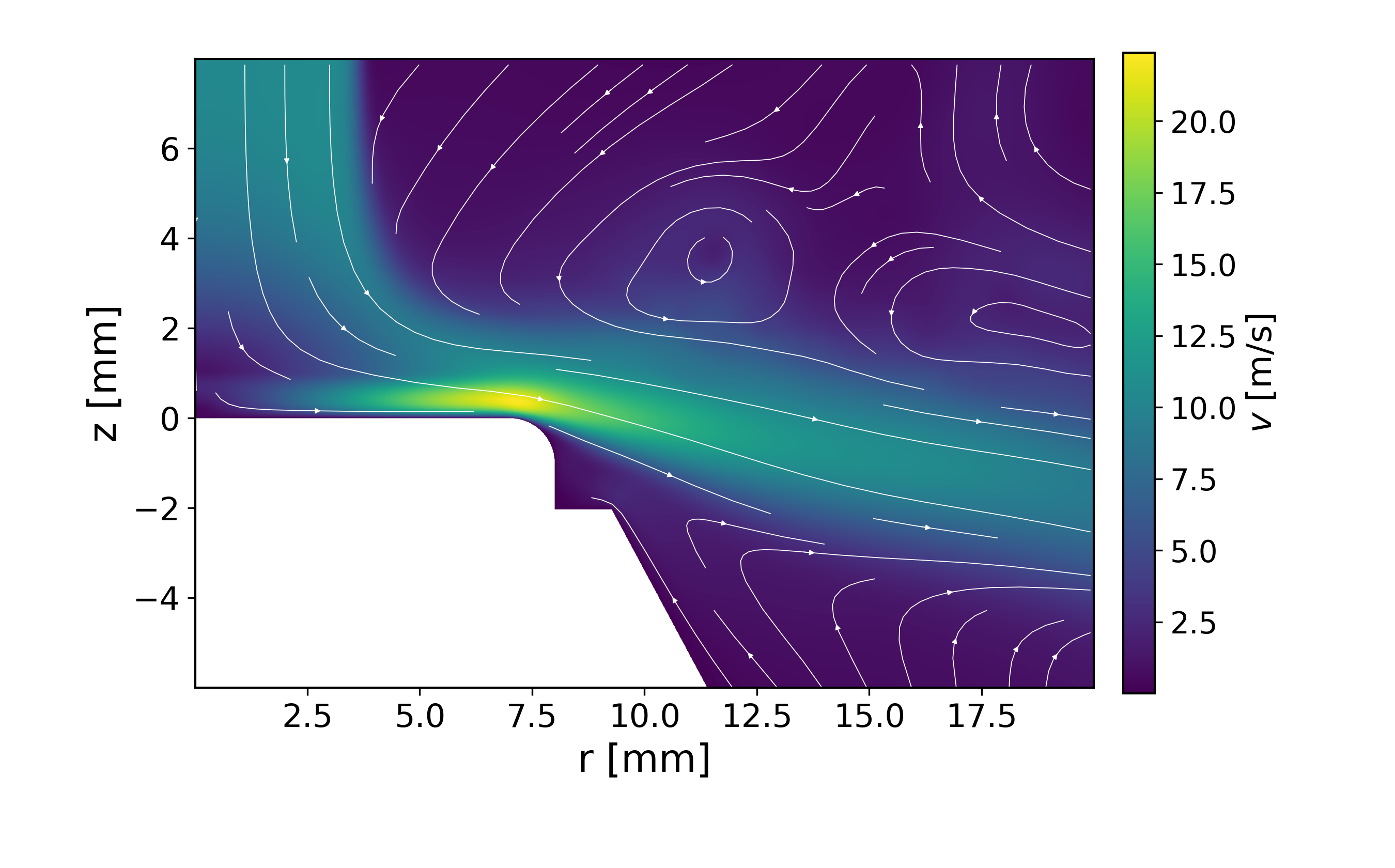}
        \caption{Baseline $|\mathbf{v}|$}
    \end{subfigure}
    \hfill
    \begin{subfigure}[t]{0.49\textwidth}
        \centering
        \includegraphics[width=\linewidth]{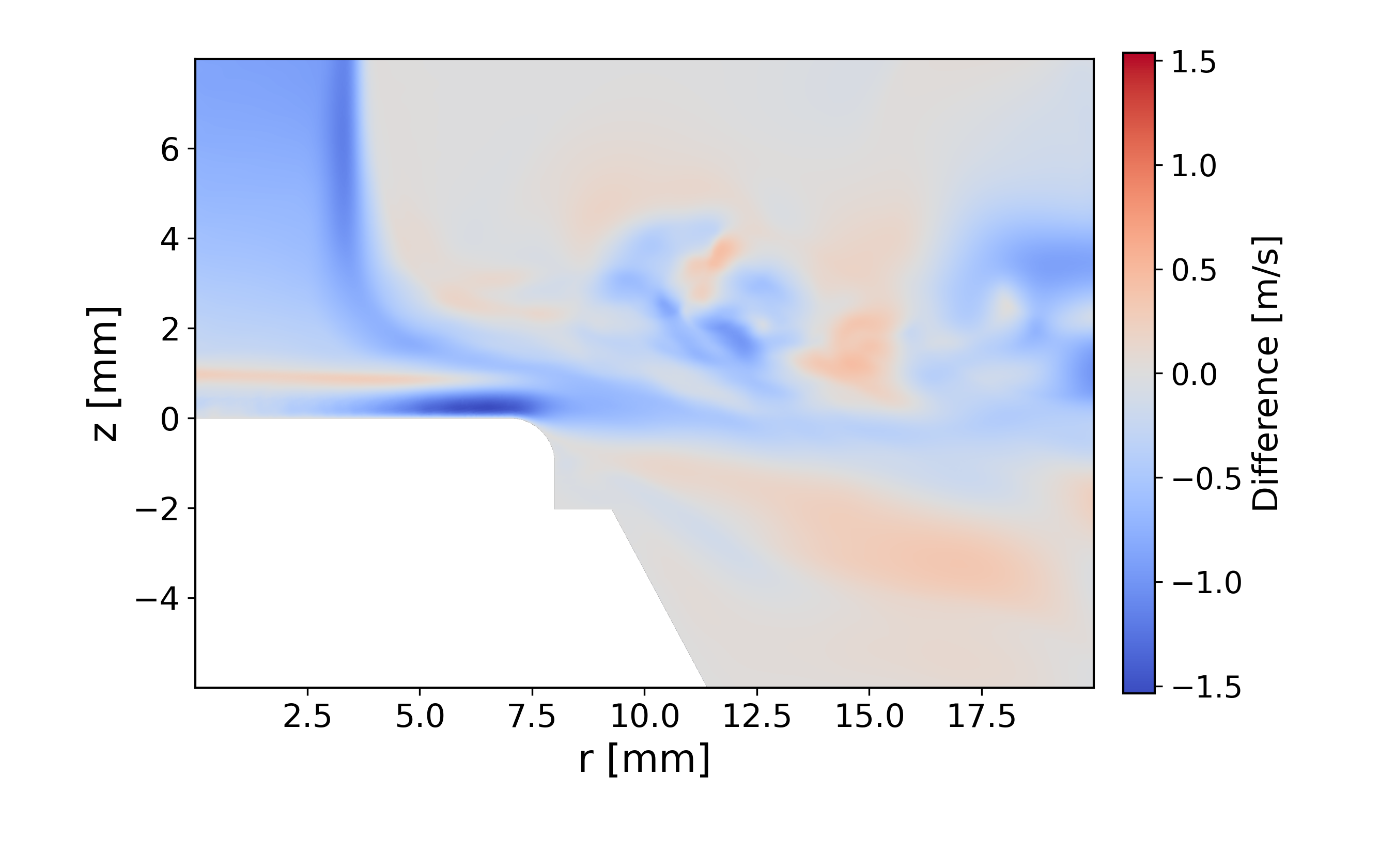}
        \caption{\textit{A priori} Q1D NN $\Delta|\mathbf{v}|$}
    \end{subfigure}

    \medskip

    \begin{subfigure}[t]{0.49\textwidth}
        \centering
        \includegraphics[width=\linewidth]{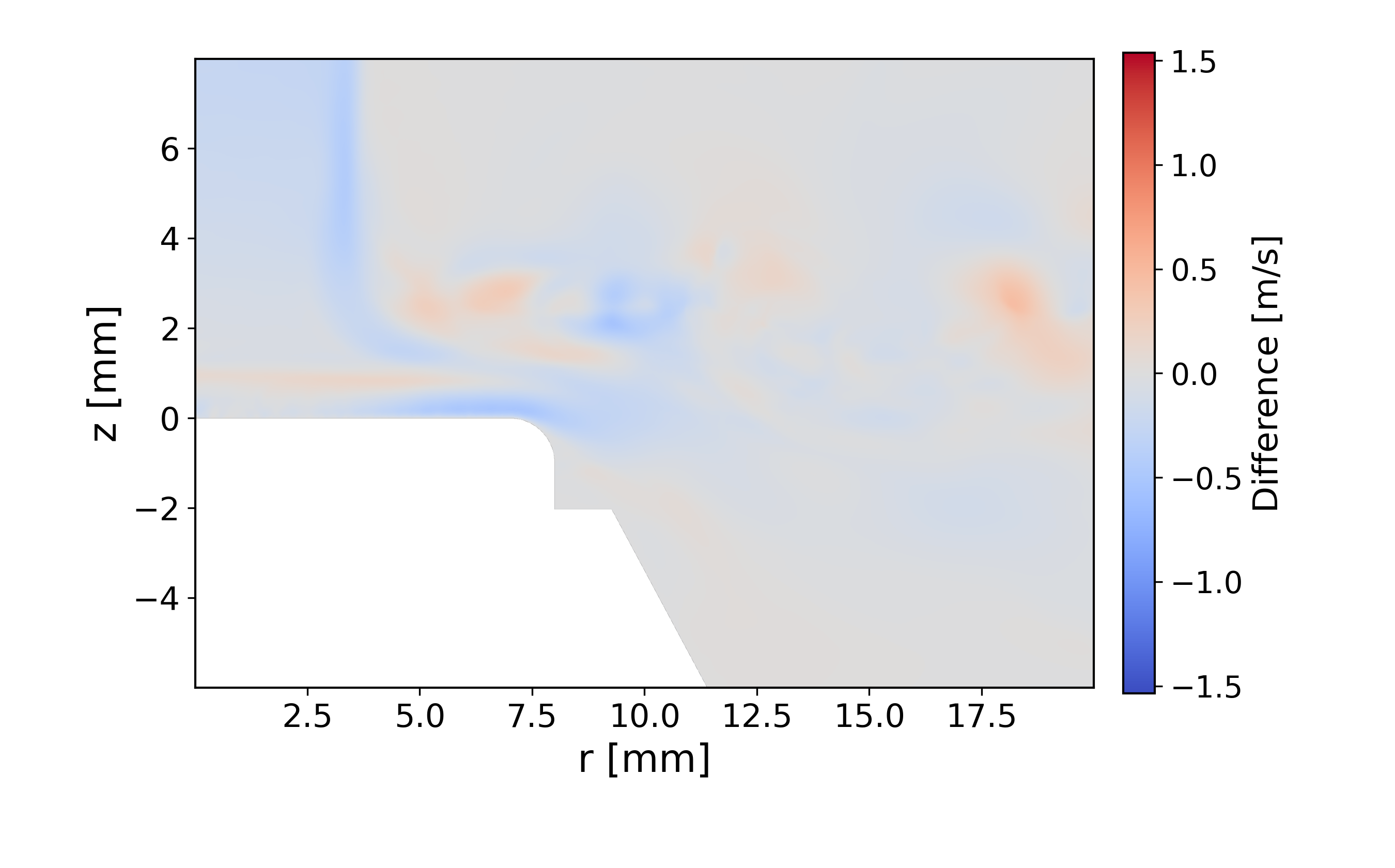}
        \caption{Standard NN $\Delta|\mathbf{v}|$}
    \end{subfigure}
    \hfill
    \begin{subfigure}[t]{0.49\textwidth}
        \centering
        \includegraphics[width=\linewidth]{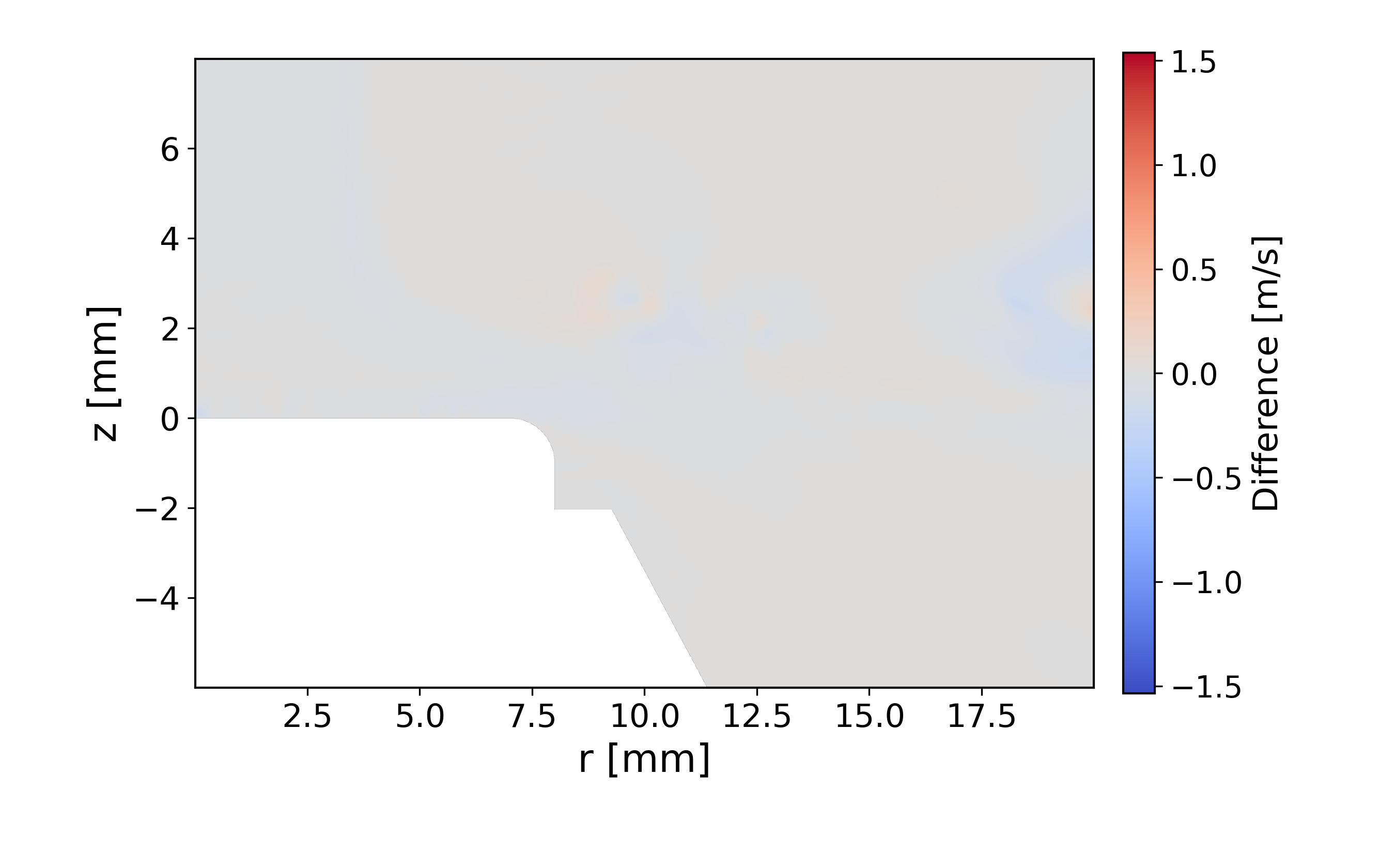}
        \caption{Greedy NN $\Delta|\mathbf{v}|$}
    \end{subfigure}

    \medskip

    \begin{subfigure}[t]{0.49\textwidth}
        \centering
        \includegraphics[width=\linewidth]{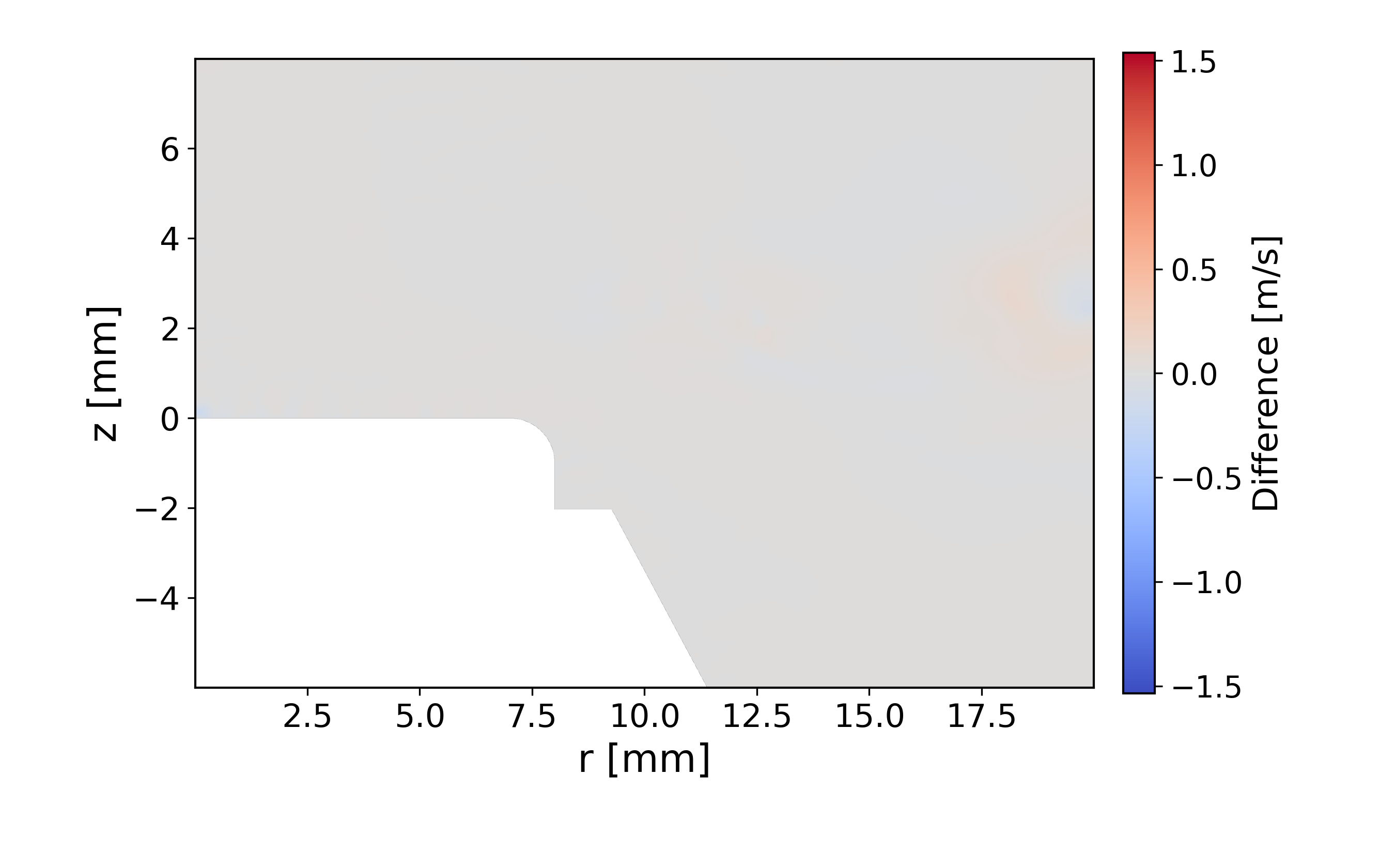}
        \caption{Preconditioned NN $\Delta|\mathbf{v}|$}
    \end{subfigure}
    \caption{Time-averaged Baseline velocity magnitude and signed differences between each neural-network case and the Baseline.}
    \label{2DT_velocity}
\end{figure}

\begin{table}[!htbp]
\centering
\caption{Area-weighted relative $L_2$ errors of the time-averaged fields with respect to the Baseline.}\label{field_l2_errors}
\begin{tabular}{lcccc}
\toprule
Case & $\overline{T}$ [\%] & $\overline{|\mathbf{v}|}$ [\%] & $\overline{\mathbf{v}}$ [\%] & Avg. [\%] \\
\midrule
\textit{A priori} Q1D NN & 5.72 & 5.93 & 7.20 & \textbf{6.28} \\
Standard NN & 1.77 & 1.90 & 2.42 & \textbf{2.03} \\
Greedy NN & 0.51 & 0.51 & 0.83 & \textbf{0.62} \\
Preconditioned NN & 0.30 & 0.26 & 0.41 & \textbf{0.33} \\
\bottomrule
\end{tabular}
\end{table}

Prediction accuracy is evaluated using regression rate $\dot{z}$, flame standoff $\ell$, and time-averaged fields.
Figures~\ref{2DT_temperature} and \ref{2DT_velocity} compare the time-averaged temperature and velocity fields. All four NN cases preserve the opposed-flow flame topology, with good accuracy compared to the Baseline simulation.  There is a clear monotonic trend of decreasing error with improved training data and residual treatment.
Table~\ref{field_l2_errors} summarizes this trend, with bold values showing the combined average error. The average field error decreases from 6.28\% for the \textit{a priori} Q1D NN to 2.03\% for the Standard NN, representing an approximately $3\times$ error reduction from in-situ training alone.
The Greedy NN methodology further reduces the average error to 0.62\%, by including residual screening, fallback, and retraining, and recovers nearly identical speedup to direct NN inference.
The Preconditioned NN gives the lowest average error of 0.33\% by supplying the NN prediction as the initial guess for the nonlinear pyrolysis solver and provides intermediate speedup over the baseline condition.  The small differences in accuracy are due to the slightly different boundary solutions obtained by the nonlinear convergence with different initial guesses (Newton convergence terminates after a threshold tolerance is met).

\begin{figure}[!htbp]
    \centering
    \begin{subfigure}[t]{0.49\textwidth}
        \centering
        \includegraphics[width=\linewidth]{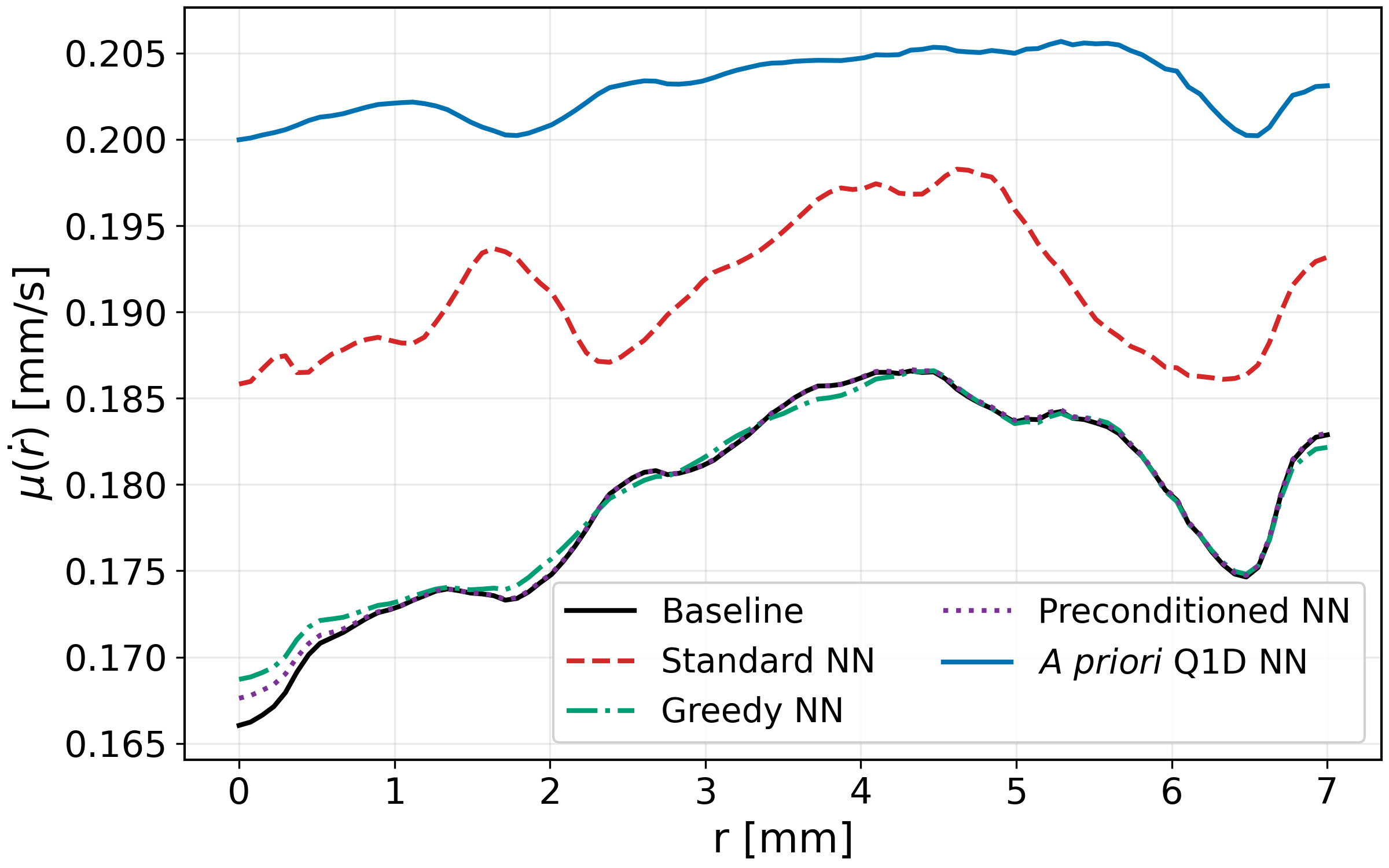}
        \caption{Mean regression rate}
    \end{subfigure}
    \hfill
    \begin{subfigure}[t]{0.49\textwidth}
        \centering
        \includegraphics[width=\linewidth]{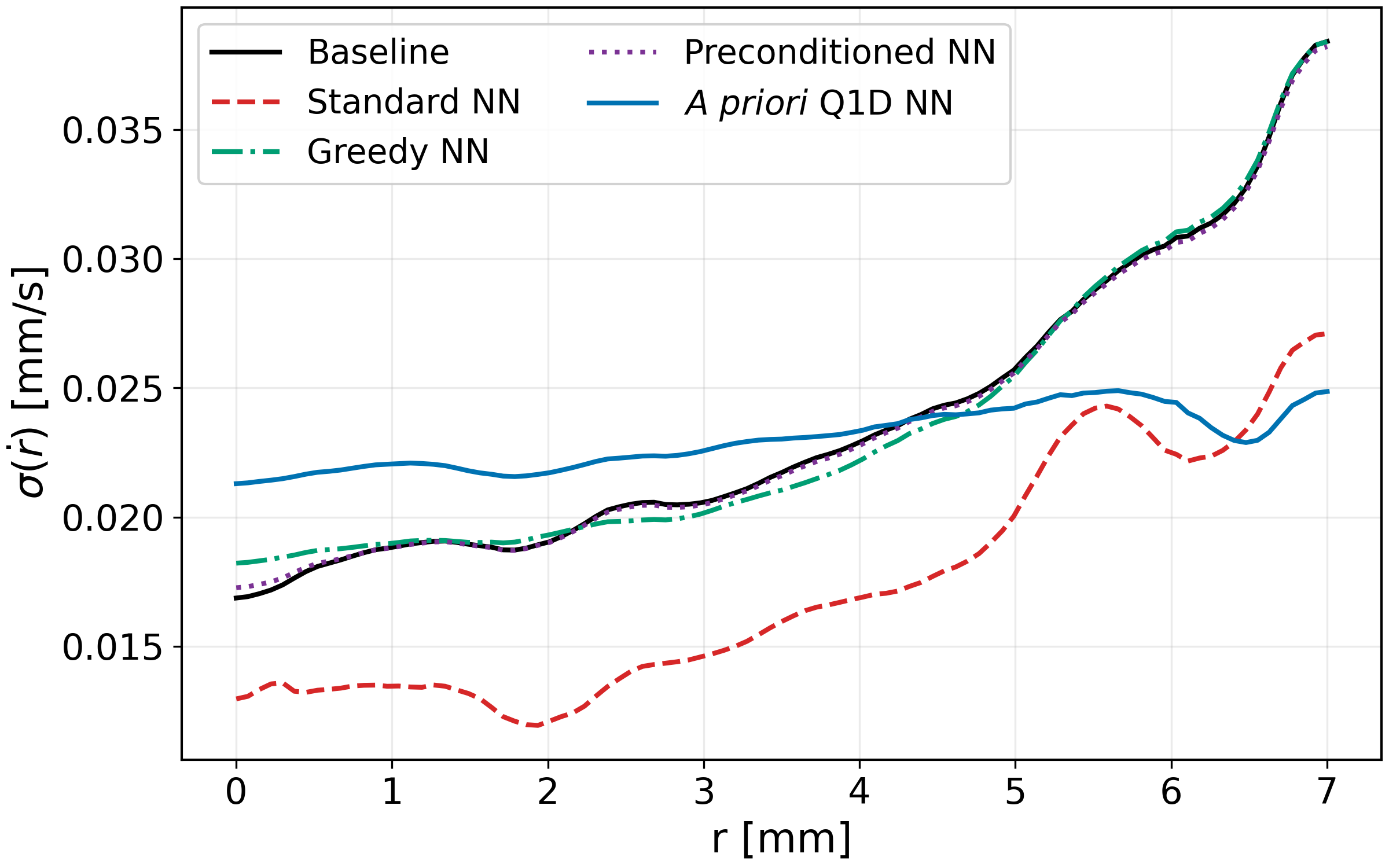}
        \caption{Regression rate standard deviation}
    \end{subfigure}

    \medskip

    \begin{subfigure}[t]{0.49\textwidth}
        \centering
        \includegraphics[width=\linewidth]{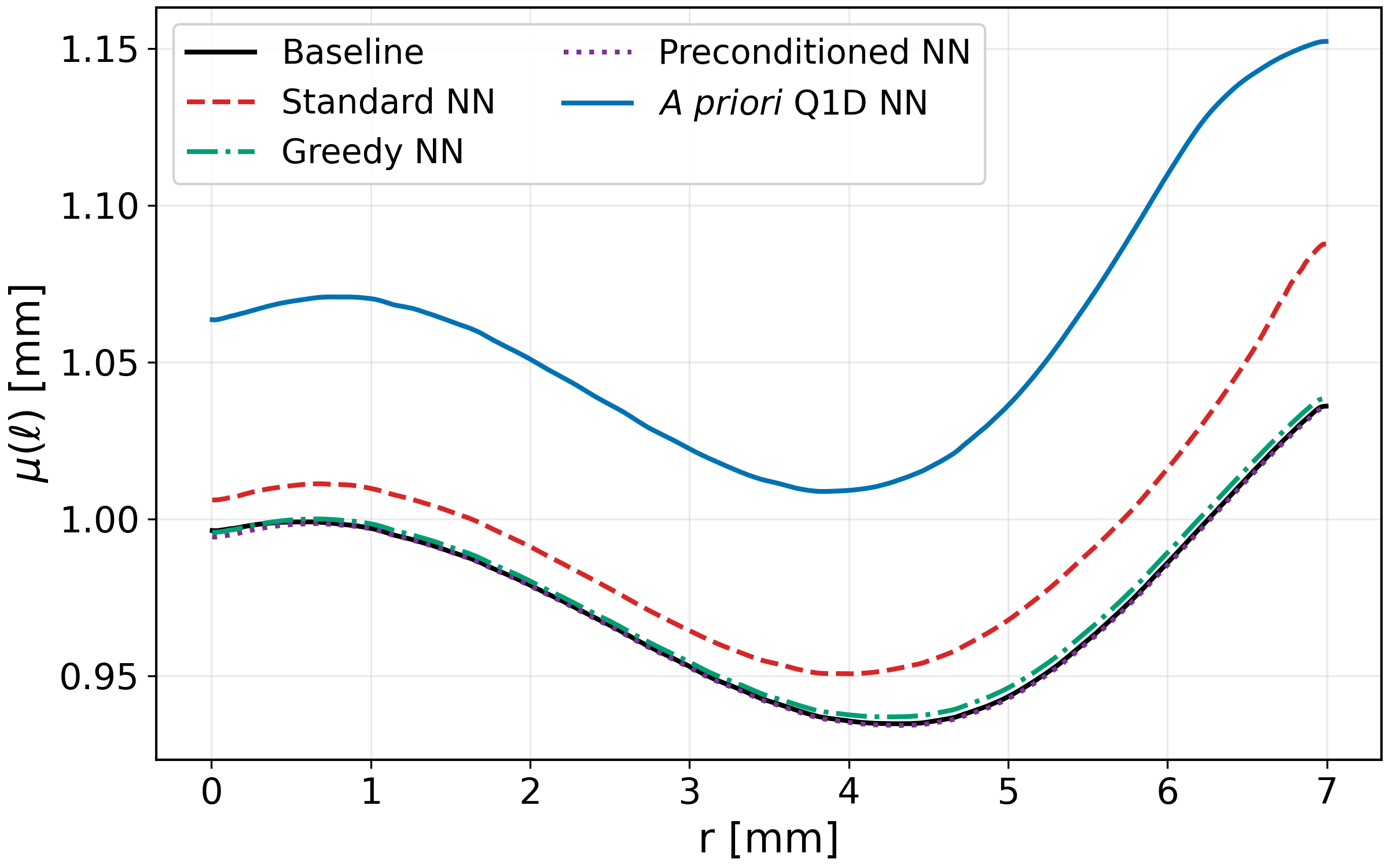}
        \caption{Mean flame standoff}
    \end{subfigure}
    \hfill
    \begin{subfigure}[t]{0.49\textwidth}
        \centering
        \includegraphics[width=\linewidth]{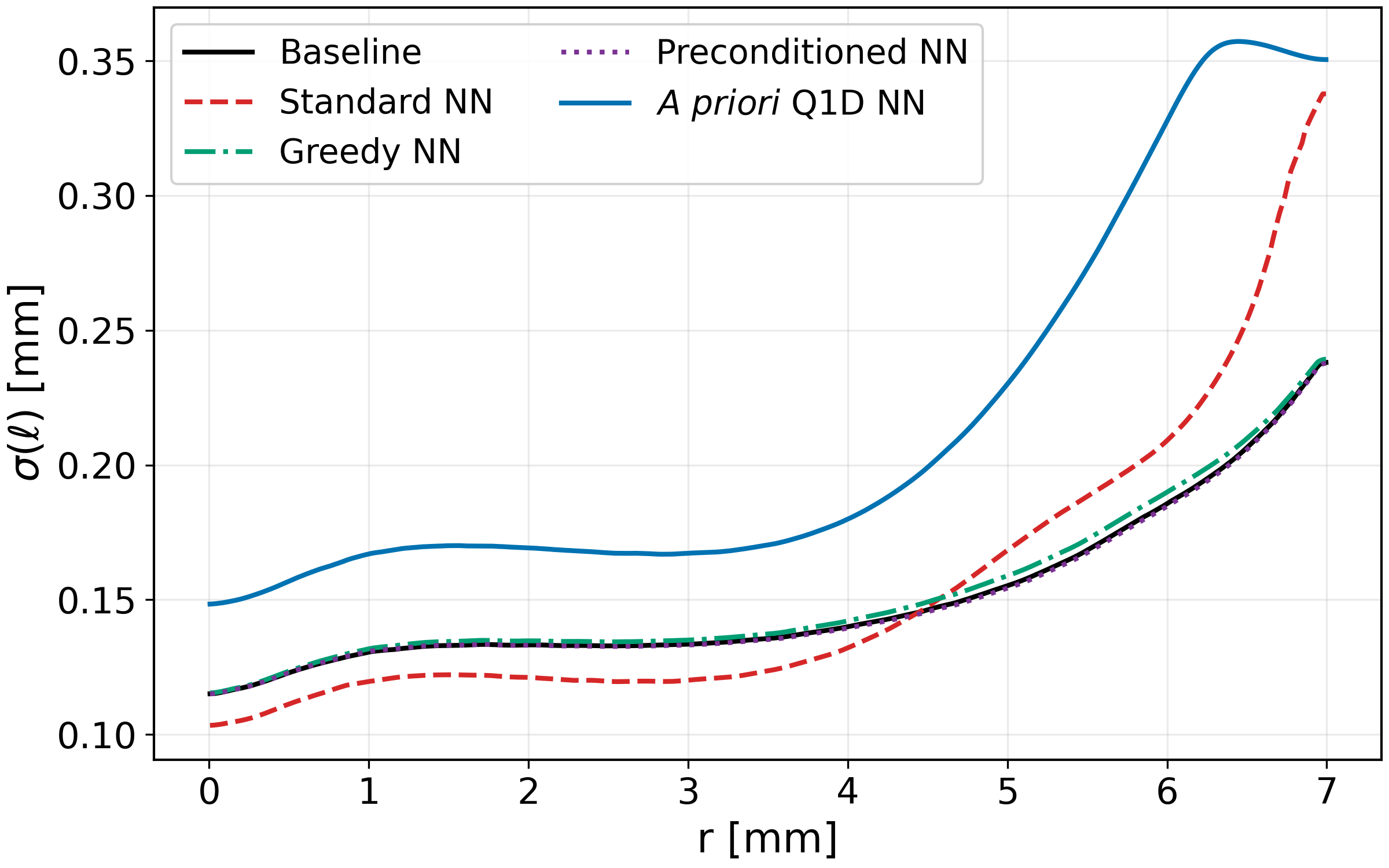}
        \caption{Flame standoff standard deviation}
    \end{subfigure}
    \caption{Radial statistics of the OFB regression rate and flame standoff.}
    \label{ft_rdot}
\end{figure}

Figure~\ref{ft_rdot} compares radial profiles of the mean and standard deviation of regression rate and flame standoff, with results summarized in Table~\ref{statistic_l2_errors}.  Again, there is a clear increase in prediction accuracy with improved training data and residual treatment.  The Greedy NN and Preconditioned NN match the Baseline condition to high accuracy, with average errors of 1.08\% and 0.30\%, respectively.  Interestingly, temporal variability is more sensitive to model error than the mean response.  For the static NNs (\textit{a priori} Q1D NN and Standard NN), the lack of state diversity in the training data results in a ``flattened'' model response that returns predictions that lie within the training dataset.  The model remains fixed as the flow evolves to a novel state, resulting in less variability in the surface regression rate.

\begin{figure}[!htbp]
    \centering
    \begin{subfigure}[t]{0.49\textwidth}
        \centering
        \includegraphics[width=\linewidth]{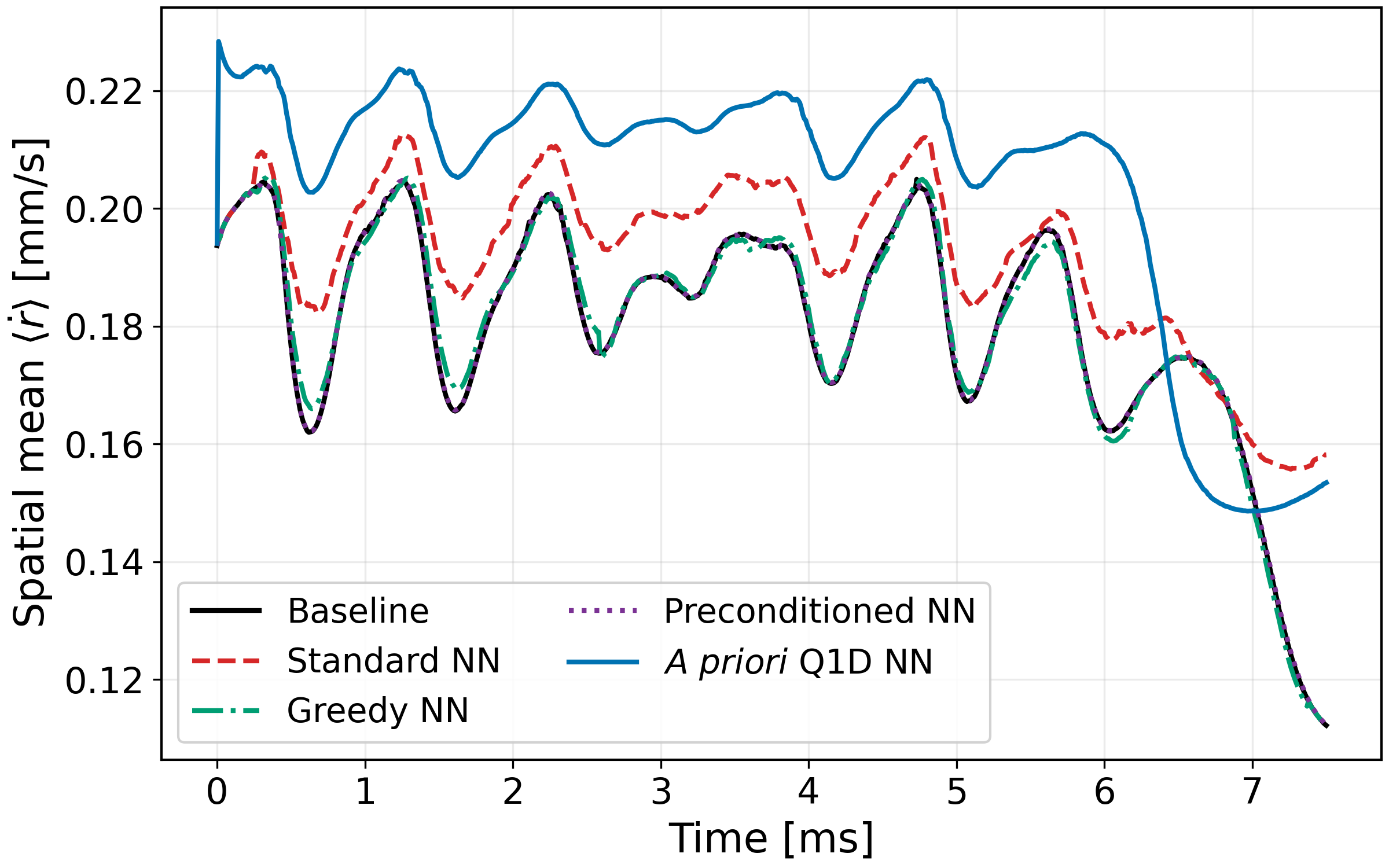}
        \caption{Regression rate history}
    \end{subfigure}
    \hfill
    \begin{subfigure}[t]{0.49\textwidth}
        \centering
        \includegraphics[width=\linewidth]{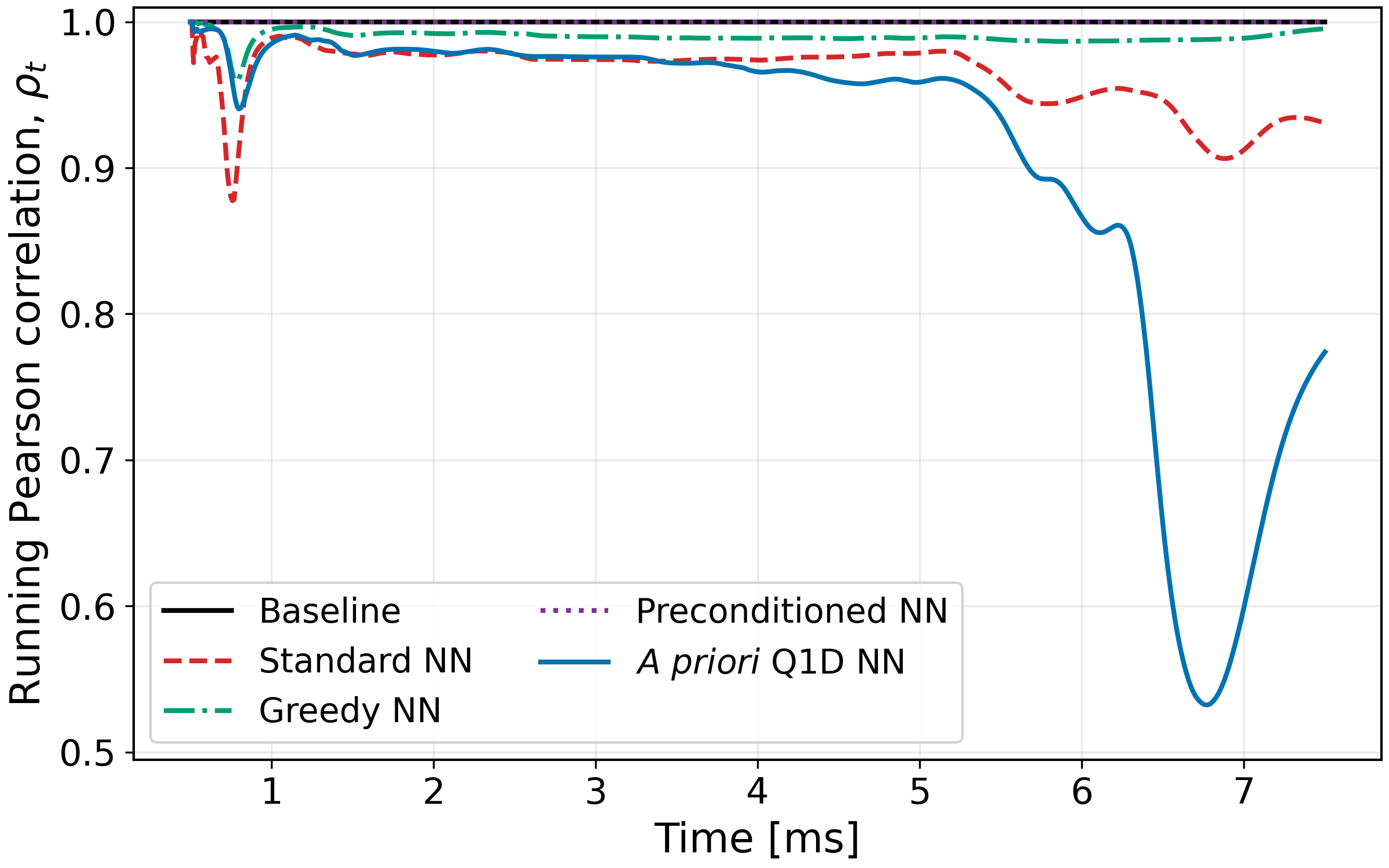}
        \caption{Regression rate running Pearson correlation}
    \end{subfigure}

    \medskip

    \begin{subfigure}[t]{0.49\textwidth}
        \centering
        \includegraphics[width=\linewidth]{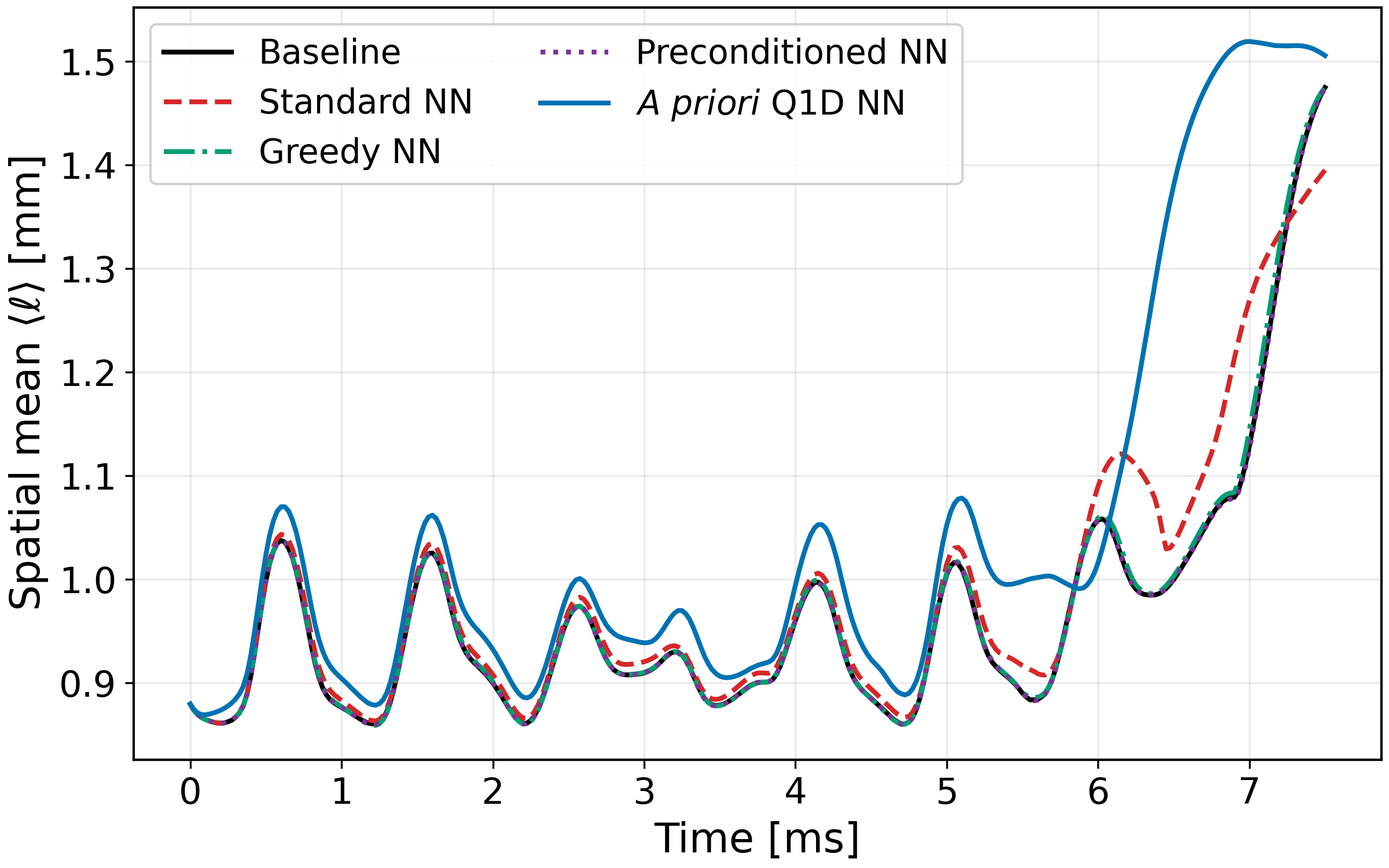}
        \caption{Flame standoff history}
    \end{subfigure}
    \hfill
    \begin{subfigure}[t]{0.49\textwidth}
        \centering
        \includegraphics[width=\linewidth]{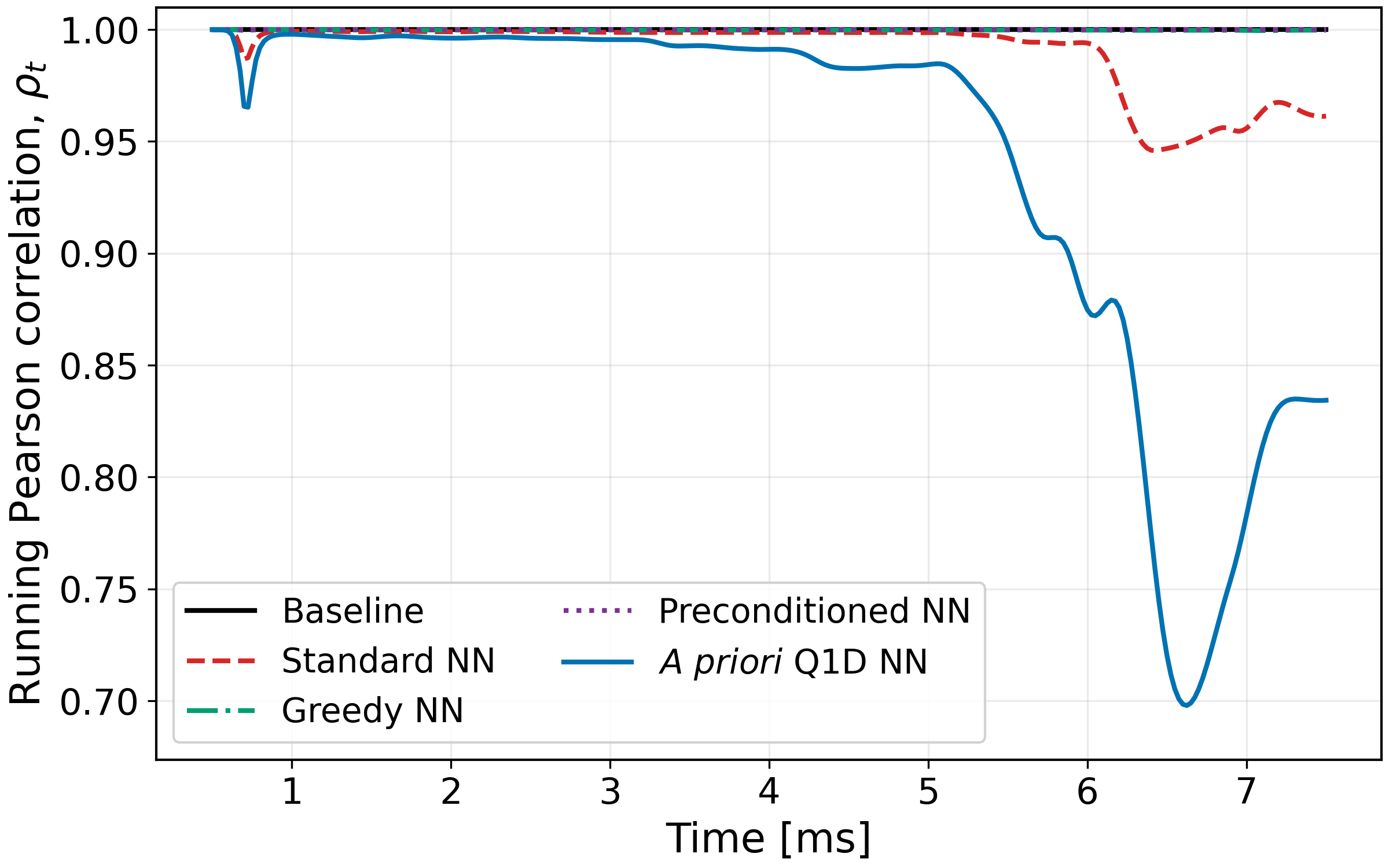}
        \caption{Flame standoff running Pearson correlation}
    \end{subfigure}
    \caption{Spatial-mean OFB time histories and their running Pearson correlations with the Baseline.}
    \label{ofb_histories}
\end{figure}

This is highlighted in Fig.~\ref{ofb_histories}, which compares the spatial-mean time histories and their running correlations with the Baseline.  The regression rates have far less variability for both static models, remaining clustered around their training datasets.  The flame standoff is generally less sensitive, as it is dependent on the coupling of the regression rate with the reacting flow solution.  Both static models retain a positive regression rate bias, with the \textit{a priori} Q1D quickly departing from the reference trajectory.  The Greedy NN remains closer to the Baseline through residual screening and nonlinear fallback, improving both the regression rate and flame standoff histories.  The Preconditioned NN provides the closest trajectory agreement because each predicted state is subsequently converged through the nonlinear equations.  Divergence of the static models is particularly pronounced beyond 6~ms, as the flow solutions have had time to decouple and the flame is subject to a large vortex oscillation.  The running Pearson correlations show both static models gradually diverging from the Baseline as simulation time increases.

\begin{table}[!htbp]
\centering
\caption{Relative $L_2$ errors of the radial regression rate and flame standoff profiles with respect to the Baseline.}\label{statistic_l2_errors}
\begin{tabular}{lccccc}
\toprule
& \multicolumn{2}{c}{Regression rate [\%]} & \multicolumn{2}{c}{Flame standoff [\%]} & \\
Case & $\mu(\dot{z})$ & $\sigma(\dot{z})$ & $\mu(\ell)$ & $\sigma(\ell)$ & Avg. [\%] \\
\midrule
\textit{A priori} Q1D NN & 13.59 & 19.42 & 9.05 & 49.60 & \textbf{22.91} \\
Standard NN & 7.14 & 27.01 & 2.25 & 16.94 & \textbf{13.33} \\
Greedy NN & 0.40 & 2.03 & 0.22 & 1.65 & \textbf{1.08} \\
Preconditioned NN & 0.18 & 0.57 & 0.07 & 0.37 & \textbf{0.30} \\
\bottomrule
\end{tabular}
\end{table}

Table~\ref{axial_l2_errors} provides an additional comparison of the time-averaged flow and species profiles at $r=3.5$~mm. The \textit{a priori} Q1D NN gives an average error of 13.20\%, which decreases to 3.23\% using the in-situ Standard NN. The Greedy NN further reduces the average error to 0.43\%, with every profile error below 1\%, while the Preconditioned NN gives the lowest average error of 0.06\%.

\begin{table}[!htbp]
\centering
\caption{Relative $L_2$ errors of the time-averaged axial profiles at $r=3.5$~mm with respect to the Baseline.}\label{axial_l2_errors}
\small
\begin{tabular}{lcccc}
\toprule
Quantity & \textit{A priori} Q1D NN [\%] & Standard NN [\%] & Greedy NN [\%] & Preconditioned NN [\%] \\
\midrule
$T$ & 10.34 & 2.47 & 0.24 & 0.05 \\
$v_r$ & 4.29 & 1.17 & 0.19 & 0.04 \\
$v_z$ & 9.02 & 3.38 & 0.23 & 0.12 \\
$Y_{\mathrm{CO}}$ & 14.21 & 3.30 & 0.76 & 0.06 \\
$Y_{\mathrm{CO_2}}$ & 15.33 & 3.56 & 0.30 & 0.07 \\
$Y_{\mathrm{H_2O}}$ & 12.66 & 2.76 & 0.26 & 0.06 \\
$Y_{\mathrm{OH}}$ & 25.12 & 6.97 & 0.61 & 0.11 \\
$Y_{\mathrm{C_4H_6}}$ & 17.89 & 3.01 & 0.99 & 0.03 \\
$Y_{\mathrm{O_2}}$ & 9.98 & 2.46 & 0.24 & 0.05 \\
\midrule
\textbf{Avg.} & \textbf{13.20} & \textbf{3.23} & \textbf{0.43} & \textbf{0.06} \\
\bottomrule
\end{tabular}
\end{table}

\FloatBarrier

\subsection{Generalization in SFRJ Simulations}

\begin{figure}[!htbp]
    \centering
    \begin{subfigure}[t]{0.49\textwidth}
        \centering
        \includegraphics[width=\linewidth]{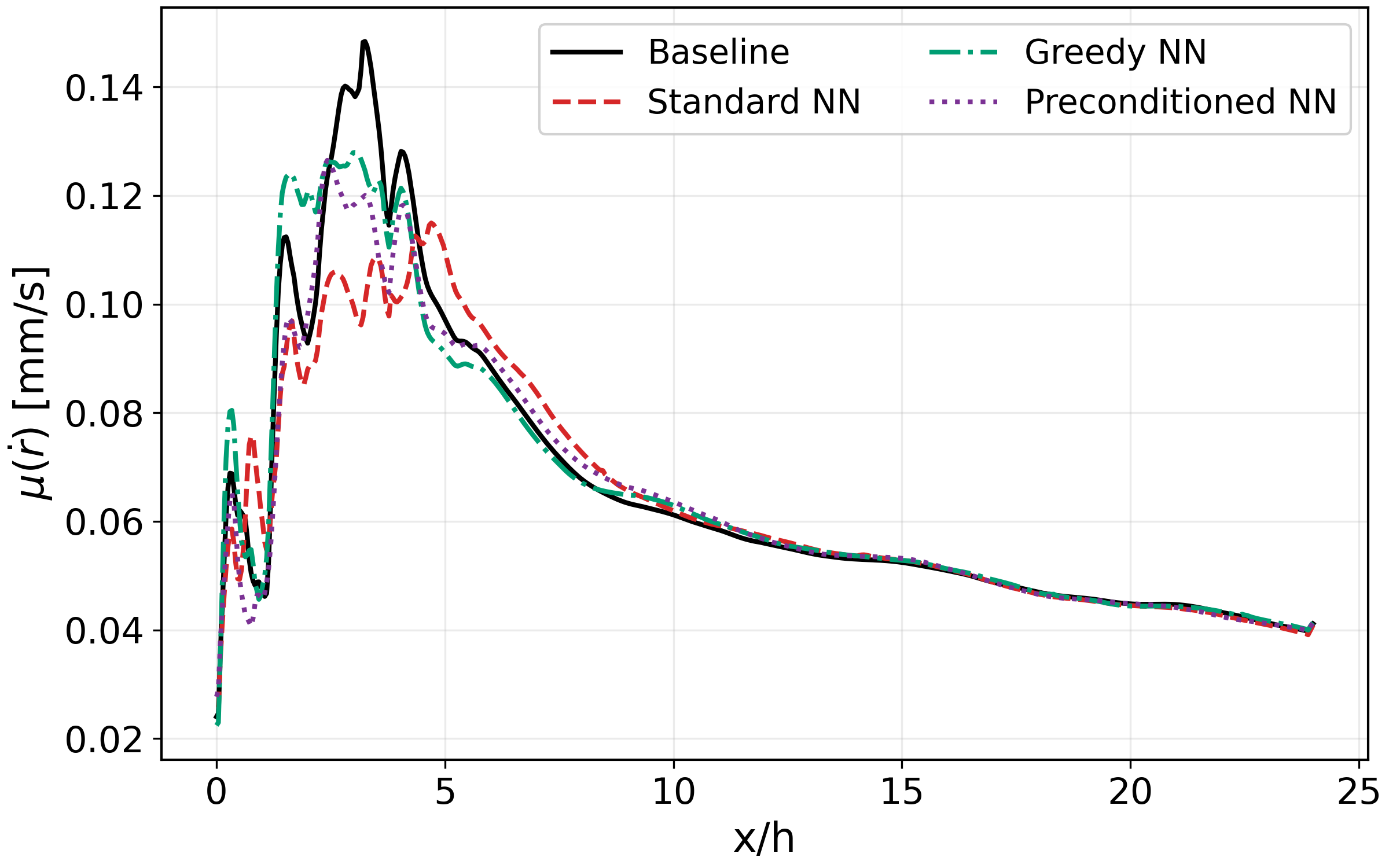}
        \caption{Mean regression rate}
    \end{subfigure}
    \hfill
    \begin{subfigure}[t]{0.49\textwidth}
        \centering
        \includegraphics[width=\linewidth]{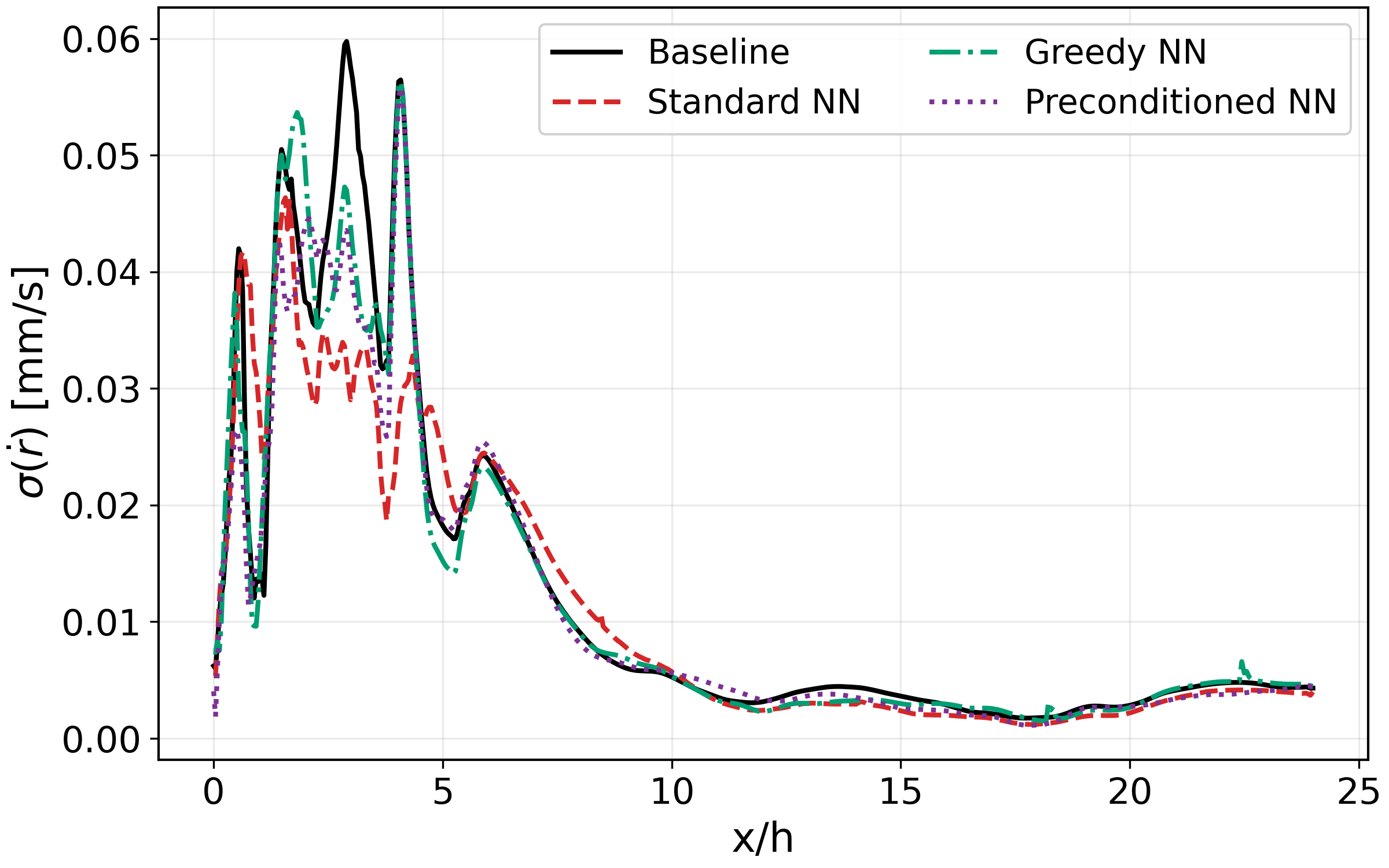}
        \caption{Regression-rate standard deviation}
    \end{subfigure}
    \caption{SFRJ spatial statistics of the surface regression rate.}
    \label{sfrj_regression_statistics}
\end{figure}

To evaluate the methodology's generalization, simulations are performed in an SFRJ geometry.
The compact opposed-flow flame is replaced by a more challenging developing reacting boundary layer downstream of a backward-facing step, while retaining the same reacting-flow equations, pyrolysis model, NN architecture, and residual definition. Figure~\ref{sfrj_regression_statistics} compares the mean and standard deviation of the surface regression rate over the sampling period. The largest differences occur within the recirculation region ($0<x/h<6$), where the regression rate and its temporal variability are greatest. All four solutions approach a common response farther downstream, indicating a zonal approach mixing models may result in the best blend of overall simulation accuracy and cost. The Standard NN underpredicts both the mean regression peak and its variability, resulting in relative $L_2$ errors of 13.86\% and 30.85\%, respectively. The Greedy NN provides the closest overall agreement, reducing these errors to 7.40\% and 14.57\%. For every NN treatment, the standard-deviation error exceeds the mean-profile error, indicating that reproducing the transient surface response is more demanding than recovering its time-averaged behavior. The concentration of these errors within the recirculation region is consistent with the larger variations in near-wall composition and heat transfer produced by the separated flow.

\begin{figure}[!htbp]
    \centering
    \begin{subfigure}[t]{0.49\textwidth}
        \centering
        \includegraphics[width=\linewidth]{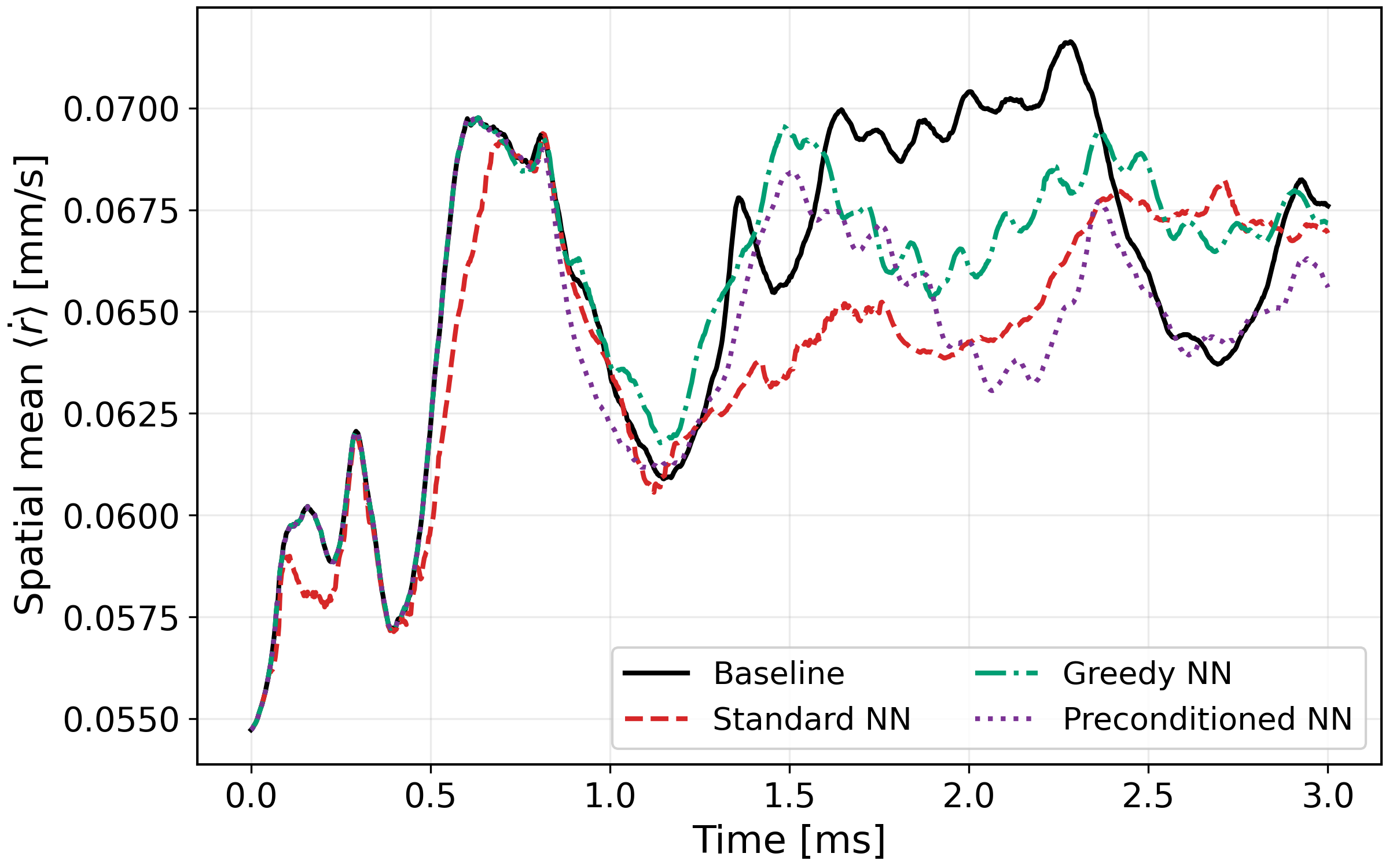}
        \caption{Spatial-mean regression-rate history}
    \end{subfigure}
    \hfill
    \begin{subfigure}[t]{0.49\textwidth}
        \centering
        \includegraphics[width=\linewidth]{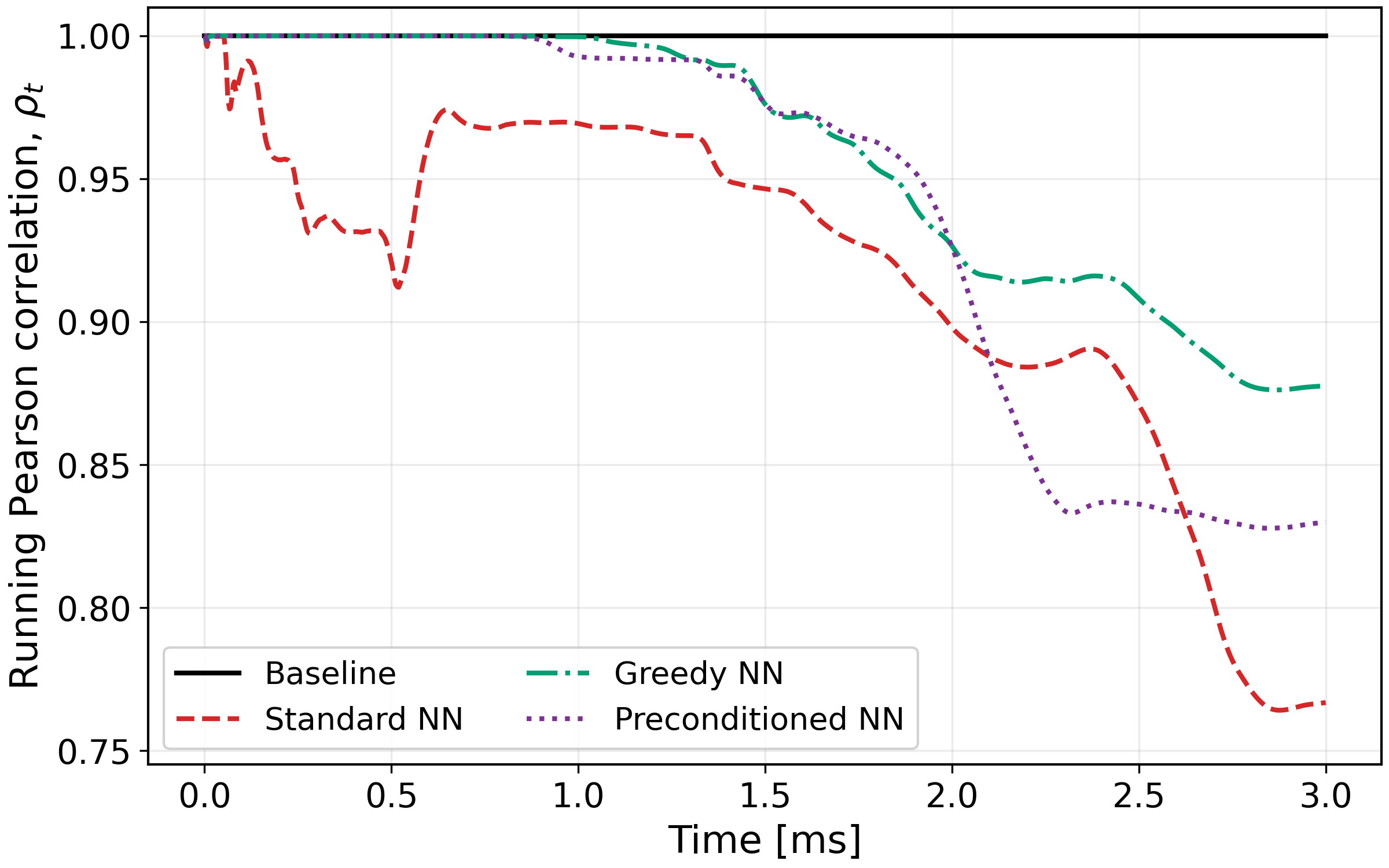}
        \caption{Running Pearson correlation}
    \end{subfigure}
    \caption{SFRJ spatial-mean regression-rate histories and running Pearson correlations with the Baseline.}
    \label{sfrj_regression_history}
\end{figure}

Figure~\ref{sfrj_regression_history} compares the spatial-mean regression-rate histories and their running Pearson correlations with the Baseline. The solutions initially follow the same trajectory before separating after approximately 1~ms. The Standard NN develops a persistent low bias, while the Greedy NN remains closest to the Baseline through most of the sampled interval. The Baseline mean regression rate is 0.066~mm/s. The Standard, Greedy, and Preconditioned NN differences relative to the Baseline are $-2.37\%$, $-0.190\%$, and $-2.17\%$, respectively. The Greedy NN also gives the largest temporal correlation (0.8691), compared with 0.7580 for the Standard NN and 0.8187 for the Preconditioned NN. Interestingly, the Preconditioned NN does not provide the closest trajectory agreement even though every boundary state is converged through the nonlinear model. Small differences in the unsteady flow solution accumulate over time and decorrelate the resulting trajectories.  This is more pronounced in this geometry compared to the OFB due to larger unsteady oscillations and stronger coupling between the flow and solid fuel pyrolysis. The higher Greedy correlation should therefore not be interpreted as greater pointwise boundary-state accuracy than the Preconditioned NN. Instead, it indicates that the Greedy trajectory remains closer to the Baseline over the finite sampling interval, whereas small perturbations in the fully converged Preconditioned calculation produce a different turbulent solution.

\begin{figure}[!htbp]
    \centering
    \begin{subfigure}[t]{0.49\textwidth}
        \centering
        \includegraphics[width=\linewidth]{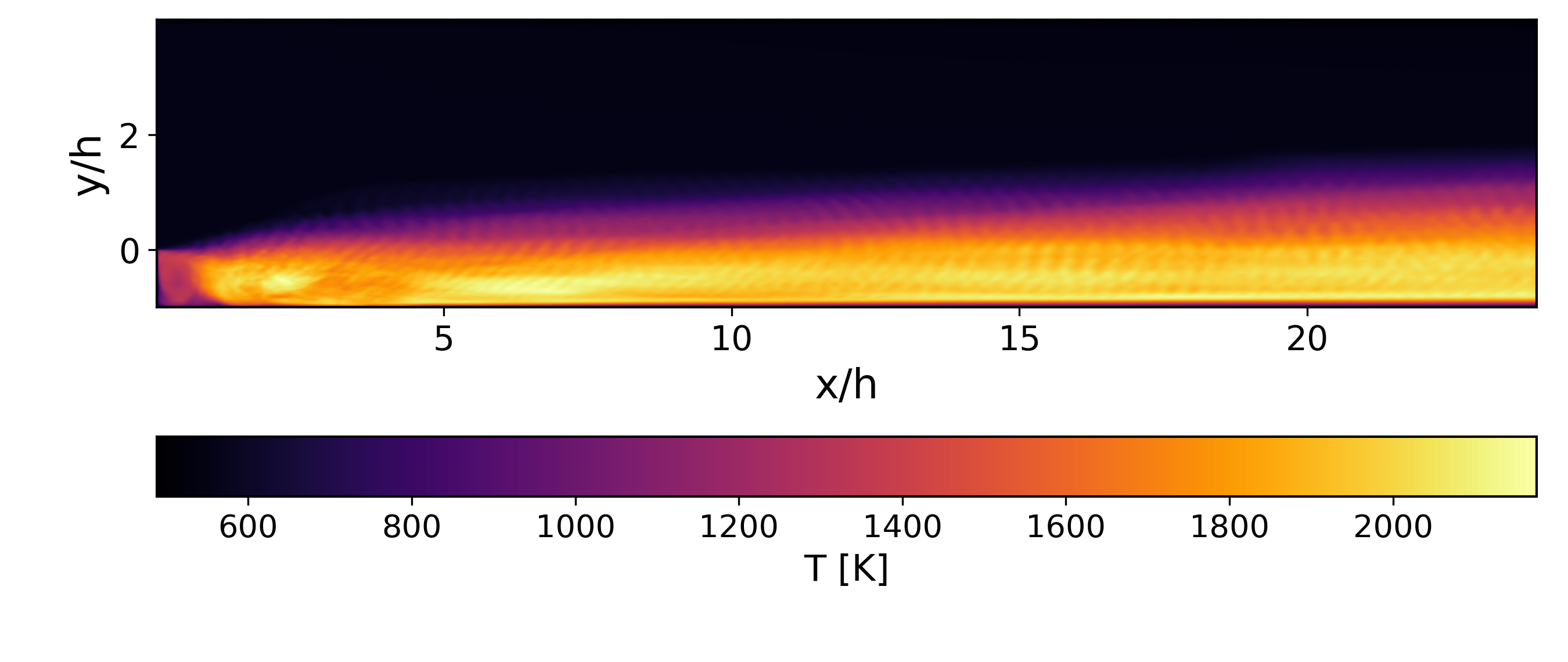}
        \caption{Baseline $T$}
    \end{subfigure}
    \hfill
    \begin{subfigure}[t]{0.49\textwidth}
        \centering
        \includegraphics[width=\linewidth]{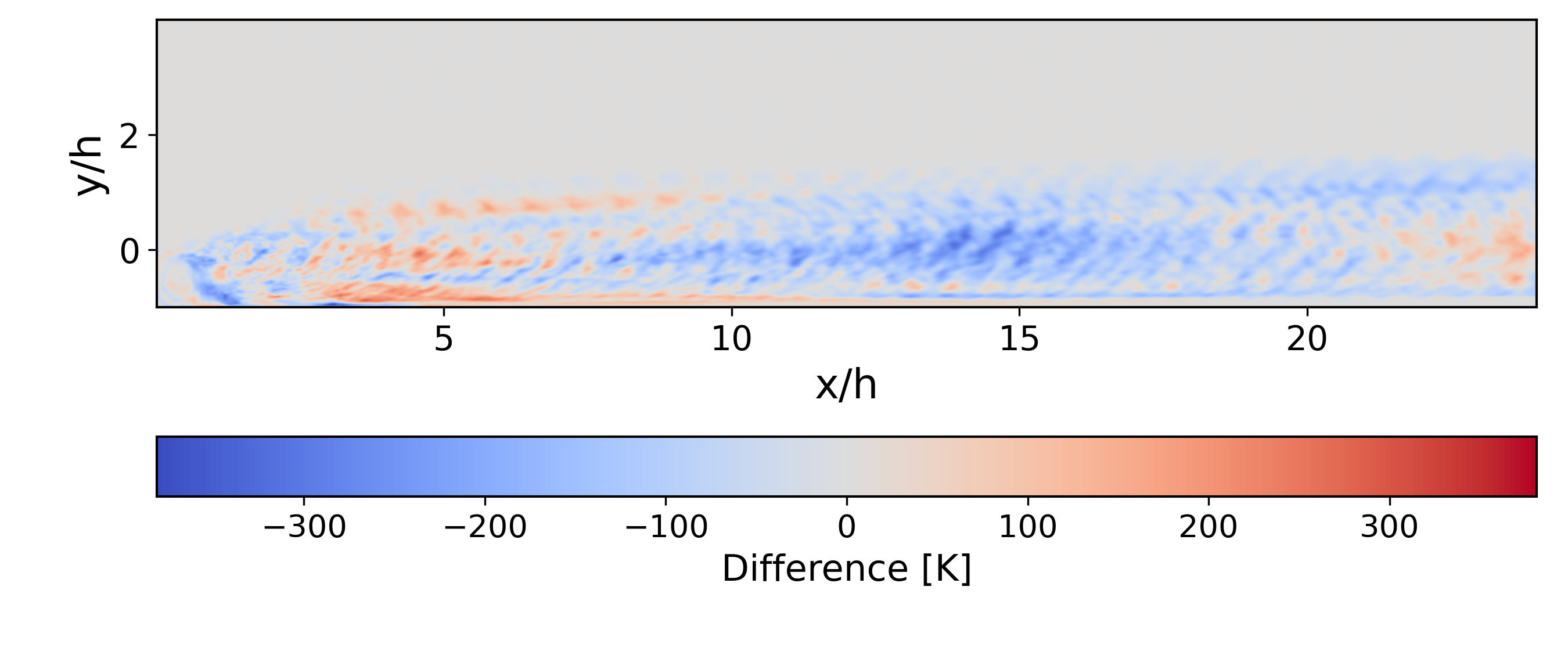}
        \caption{Standard NN $\Delta T$}
    \end{subfigure}

    \medskip

    \begin{subfigure}[t]{0.49\textwidth}
        \centering
        \includegraphics[width=\linewidth]{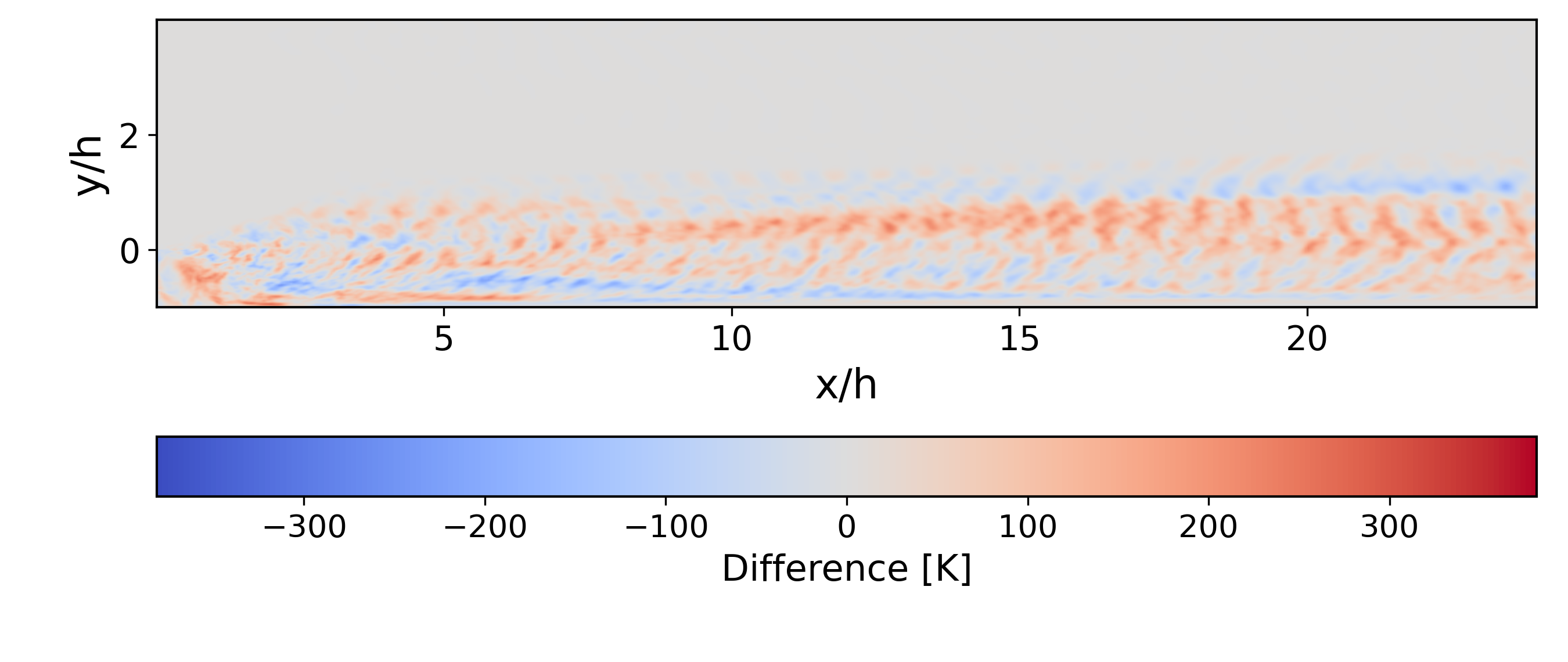}
        \caption{Greedy NN $\Delta T$}
    \end{subfigure}
    \hfill
    \begin{subfigure}[t]{0.49\textwidth}
        \centering
        \includegraphics[width=\linewidth]{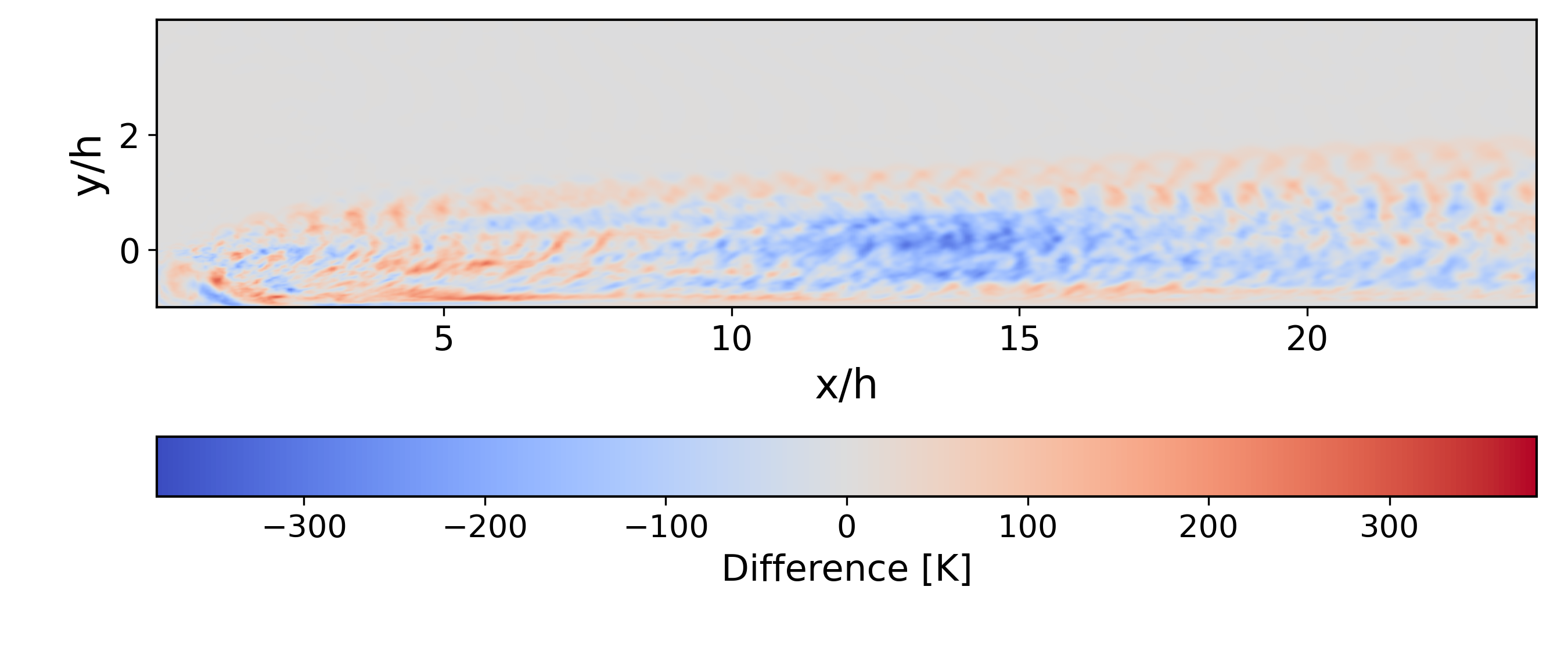}
        \caption{Preconditioned NN $\Delta T$}
    \end{subfigure}
    \caption{Time-averaged SFRJ baseline temperature and signed differences between each neural-network case and the Baseline.}
    \label{sfrj_temperature_fields}
\end{figure}

The time-averaged temperature fields over the sampling period are shown in Fig.~\ref{sfrj_temperature_fields}. All three NN treatments retain the developing reacting-layer structure, with the largest differences occurring in the upstream recirculation region and along the developing shear layer. The Standard NN gives a temperature-field relative $L_2$ error of 5.08\% and RMSE of 56.09~K. The Greedy NN again provides the lowest error, reducing the relative $L_2$ error to 4.04\% and RMSE to 44.57~K. The Preconditioned NN gives a relative $L_2$ error of 4.71\% and RMSE of 51.97~K. Table~\ref{sfrj_error_summary} summarizes the SFRJ field, profile, and temporal errors. Overall, the residual-guided Greedy NN gives the lowest aggregate errors for the reported SFRJ comparisons. Thus, the in-situ training and residual-guidance framework is transferable across geometries, while each simulation constructs a surrogate adapted to its own interfacial state distribution.

\begin{table}[!htbp]
\centering
\caption{Summary of SFRJ errors with respect to the Baseline. Average error includes the two regression-profile errors and the temperature-field relative $L_2$ error.}\label{sfrj_error_summary}
\begin{tabular}{lcccccc}
\toprule
& \multicolumn{2}{c}{Regression rate [\%]} & \multicolumn{2}{c}{Temperature field} & & \\
Case & $\mu(\dot{z})$ & $\sigma(\dot{z})$ & Relative $L_2$ [\%] & RMSE [K] & $\rho_{\dot{z}}$ & Avg. $L_2$ [\%] \\
\midrule
Standard NN & 13.86 & 30.85 & 5.08 & 56.09 & 0.7580 & \textbf{16.60} \\
Greedy NN & 7.40 & 14.57 & 4.04 & 44.57 & 0.8691 & \textbf{8.67} \\
Preconditioned NN & 8.43 & 17.46 & 4.71 & 51.97 & 0.8187 & \textbf{10.20} \\
\bottomrule
\end{tabular}
\end{table}

\FloatBarrier

\section{Conclusions and Future Work}\label{sec4}

The present work demonstrates a fully in-situ methodology for data collection, training, inference, residual fallback, and retraining within unsteady LES of an opposed-flow burner and solid-fuel ramjet. For the HTPB pyrolysis boundary condition considered, direct NN inference reduces the single-thread boundary solve cost from 425 to 1.75~$\mu$s, corresponding to a $243\times$ speedup. NN preconditioning reduces the cost to 243~$\mu$s by halving the number of Newton iterations while retaining the original nonlinear convergence criterion.  The NN surrogates provide modest speedup on CPU hardware, but show significant reductions in total wall time per iteration on GPU architectures, reaching speedups of $>10\times$ and $4.2\times$ in the two- and three-dimensional tests, respectively. Overall, direct inference provides the largest acceleration on the tested GPU hardware.

The accuracy comparisons demonstrate that training loss alone is not a sufficient measure of deployed performance. Although the \textit{a priori} Q1D NN model produces the lowest training loss and is trained on representative Q1D flames, the deployed \textit{a priori} Q1D NN gives the largest field and radial-statistics errors. Training directly on LES states reduces the average field error from 6.28\% to 2.03\% and the average radial-statistics error from 22.91\% to 13.33\%. The combined Greedy strategy further reduces these averages to 0.62\% and 1.08\%. The Preconditioned NN provides the closest agreement because every NN prediction is converged through the baseline solver, but at a higher cost than direct inference. The Greedy NN improves accuracy over the fixed Standard NN through residual screening, fallback, and retraining while retaining direct inference for accepted states.

The SFRJ extends the methodology to a developing reacting boundary layer in a substantially different geometry. The Greedy NN gives the lowest combined SFRJ error, with regression-profile errors of 7.40\% and 14.57\% for the mean and standard deviation and a temperature-field error of 4.04\%. This demonstrates that the same in-situ framework can be applied without changing the NN architecture or residual definition, although each calculation still develops its own domain-specific training data and model.

Future work will evaluate additional engine-relevant geometries and operating conditions with stronger coupling between the boundary model and surrounding flow.
The speedup enabled through NN inference will enable the use of higher-fidelity gas-phase chemical mechanisms and pyrolysis models.
The same in-situ methodology will also be extended to other applications, including conjugate heat transfer, ablation, heterogeneous surface chemistry, and wall models, using application-specific input-output mappings and physical acceptance criteria. The present tolerance study establishes an operating compromise for the OFB configuration, but broader studies are needed to evaluate species-sensitive acceptance metrics, increased audit coverage, and the relationship between residual tolerance, fallback frequency, solution error, and end-to-end computational cost. Distributed data management and training will also be explored to extend the current root-rank implementation to substantially larger interfaces and training datasets.

\section*{Acknowledgements}\label{ack}

This work was sponsored through the NRL 6.1 Base Program and by the Office of Naval Research Hypersonic Aerothermodynamics, High-Speed Propulsion and Materials portfolio (PM: Dr. Eric Marineau).  This work was supported in part by high-performance computer time and resources from the DoD High Performance Computing Modernization Program.
\textbf{RDD} was supported by the National Research Council Postdoctoral Research Associateship Program, administered by the Fellowships Office of the National Academies of Sciences, Engineering, and Medicine.
The authors acknowledge the use of agentic AI tools to assist with code design, figure formatting, and manuscript proofreading.

\bibliographystyle{unsrtnat}
\bibliography{citations}

\end{document}